\documentclass[11pt]{article}
\usepackage{latexsym}

\usepackage{amssymb,amsbsy,amsmath,amsfonts,amssymb,amscd}
\usepackage{dsfont}
\usepackage{graphicx,color}
\usepackage{subcaption}
\usepackage{longtable, array, booktabs}
 
\usepackage{tabularx}
\usepackage{mathtools}
\newtheorem{theorem}{Theorem}[section]

\newcommand{\commentout}[1]{}

\newcommand {\bz} { {\mathbf{z}} }
\newcommand {\bx} { {\mathbf{x}} }

\newcommand{\beq}{\begin{equation}}
\newcommand{\eeq}{\end{equation}}
\newcommand{\bea} {\begin{array}{rl}}
\newcommand{\eea} {\end{array}}
\newcommand{\bepa}{\left\{ \begin{array}{l}}
\newcommand{\eepa} {\end{array}\right.}
\newtheorem{remark}[theorem]{Remark}
\usepackage{url} 
\newcommand*\diff{\mathop{}\!\mathrm{d}}
\title{Bridging scales to learn cell--cell adhesion from partial trajectory data}

\author{Jose A. Carrillo \thanks{Mathematical Institute, University of Oxford, Woodstock Road, Oxford, OX2 6GG, UK. \\Email: jose.carrillo@maths.ox.ac.uk} \and Gissell Estrada-Rodriguez \thanks{Department of Mathematics, Universitat Polit\`ecnica de Catalunya, Barcelona, Spain. Centre de Recerca Matemàtica, Bellaterra, Spain. \\Email: gissell.estrada@upc.edu } \and Susana N. Gomes \thanks{Mathematics Institute, University of Warwick, Coventry, CV4 7AL, UK. \\Email: susana.gomes@warwick.ac.uk}}
\begin{document}

\maketitle
\begin{abstract}
Cell--cell adhesion drives collective behaviors such as segregation, mixing, and invasion, but the underlying interaction parameters are not directly observable. We develop a Bayesian framework that infers these parameters from partial cell trajectories by linking microscopic stochastic dynamics with macroscopic population densities. The resulting likelihood enables estimation of adhesion strengths, repulsion radii, and nonlinear diffusion coefficients, with uncertainty quantified through preconditioned Crank–Nicolson MCMC sampling. We validate the method for one population and then estimate six parameters for two interacting populations across four distinct dynamical regimes. Experiments with synthetic trajectories show accurate recovery of the main parameters, reduced uncertainty with additional trajectories, and robustness to MCMC tuning and prior choices. The framework provides a basis for inferring quantitative interaction laws from experimental cell-trajectory data.
\end{abstract}


\section{Introduction}
Cell–cell adhesion is a fundamental biological process through which cells bind to one another via specific surface proteins. This phenomenon plays a central role in tissue formation, organ development, and collective cell migration. The importance of adhesion in driving cell sorting was established in pioneering experiments by Malcolm Steinberg, who formulated the differential adhesion hypothesis to explain morphogenetic movements \cite{steinberg2,steinberg1,steinberg3,steinberg4}. Subsequent experimental studies have revealed richer and more complex sorting behaviors, including synergistic effects of adhesion strength and repulsion \cite{katsunuma2016synergistic,matsunaga2017reelin,trush2019n}.

A wide range of mathematical models have been proposed to describe these adhesive interactions at the mesoscopic and macroscopic levels. Many of these models are based on nonlocal interaction partial differential equations (PDEs), which naturally incorporate both attractive forces at intermediate distances and strong short-range repulsion due to volume exclusion; see  \cite{carrillo2019population, CMSW2025, falco2022local, murakawa2015continuous} and \cite{BCG26} for a review. In the context of heterotypic mixtures, populations of two cell types with different adhesion properties, the macroscopic dynamics are often modeled by a coupled system of nonlinear nonlocal PDEs of the form 
\begin{equation}
\begin{aligned}
    \partial_t \rho_1&=\nabla\cdot\left(\rho_1\nabla(b (\rho_1+\rho_2)+W_{11}*\rho_1+W_{12}*\rho_2)\right)+\nabla \cdot (\Sigma_1 \nabla \rho_1)\ ,\\
    \partial_t \rho_2&=\nabla\cdot\left(\rho_2\nabla(b(\rho_1+\rho_2)+W_{22}*\rho_2+W_{21}*\rho_1) \right)+\nabla \cdot(\Sigma_2 \nabla \rho_2)\ .
\end{aligned}\label{eq: cell-cell equation}
\end{equation}
Here  $\rho_p(x,t)$ for $p=1,2$ denote the macroscopic cell densities of the two populations; $b>0$ is the {nonlinear diffusion coefficient}, modeling short-range repulsion or volume exclusion; $\Sigma_1, \, \Sigma_2>0$ are the linear diffusion (noise) coefficients arising from random cell motility, and we note that if we are in one-dimension, i.e. $d=1$, then $\Sigma_1, \Sigma_2>0$ are constants, while if $d>1$, $\Sigma_1, \, \Sigma_2$ are symmetric positive definite matrices; $W_{pq}: \mathbb{R}^d \to \mathbb{R}$ are {interaction potentials} describing pairwise attraction--repulsion forces between cells of type $p$ and $q$, and $W_{pq} * \rho_q$ denotes the spatial convolution
\[(W_{pq} * \rho_q)(x,t) = \int_{\mathbb{R}^d} W_{pq}(x-y)\,\rho_q(y,t)\,dy .
\]
The potentials $W_{pq}$ are typically composed of a medium-range attractive part and a sharply peaked repulsive core, ensuring that cells maintain finite separation. As shown in \cite{carrillo2019population, matsunaga2017reelin, murakawa2015continuous, trush2019n}, system~\eqref{eq: cell-cell equation} augmented by birth-death reaction and saturation terms qualitatively reproduces experimentally observed adhesion-driven patterns.

Typically, the available data consist of individual cell trajectories obtained from imaging experiments, such as those reported in \cite[Figure 8]{murakawa2015continuous}. The same cell type was used throughout those experiments, with different colors in \cite[Figure 8]{murakawa2015continuous} representing varying levels of cell adhesion. These were controlled by modifying specific molecules (cadherins) in the cell membrane, leading to distinct mixing patterns—either a sharp interface, as in (a), or a more diffuse, mixed interface, as in (b).

Motivated by this experimental setting, we consider data in the form of individual cell trajectories rather than direct measurements of the macroscopic population densities $\rho_1$ and $\rho_2$. To connect these two descriptions, we interpret the recorded trajectories as realizations of an underlying microscopic model in which cells move and interact with one another. A natural framework for this purpose is an interacting stochastic particle system, where the positions of cells in populations $1$ and $2$ are denoted by
$\{\bx_i^N(t)\}_{i=1}^N,\ \{\bz_j^M(t)\}_{j=1}^M$. We use the simplifying assumption that the two populations have the same size, $N=M$.
The corresponding {empirical measures},
\begin{equation}
\label{empirical measure}
\mu_{\mathbf{x}}^N(t) = \frac{1}{N}\sum_{i=1}^N \delta_{\bx_i^N(t)}, 
\qquad 
\mu_{\mathbf{z}}^N(t) = \frac{1}{N}\sum_{i=1}^N \delta_{\bz_i^N(t)},
\end{equation}
where $\delta_{\bx_i^N(t)}$ refers to the Dirac delta measure centered at the point $\bx_i^N(t)$, converge in a suitable sense, as $N\to\infty$, to densities $\rho_1,\rho_2$, respectively, that satisfy the PDE system~\eqref{eq: cell-cell equation}. Notice that the empirical measures are stochastic measures, and as such, the alluded convergence has to be rigorously defined; see, for instance, \cite{jabin2017mean,oelschlager1990large,sznitman2006topics}. We point out that suitable scalings in terms of the number of particles and the potentials have to be chosen; see, for instance \cite{carrillo2019population}. This mean-field/moderate scaling limit provides the mathematical bridge connecting microscopic cell trajectories with macroscopic PDE descriptions; see \cite{CG26,carrillo2025propagation} and the references therein for further discussions on the scalings.

Our goal is to estimate key biophysical parameters governing adhesion and repulsion from individual trajectory data. These include  (i) interaction strengths and (ii) characteristic radii of repulsion, both contained in the potentials $W_{pq}$, and (iii) the nonlinear diffusion coefficient $b$. We will assume we know the attraction radius, as this is well understood biologically from the cell's protrusions or filopodia. We develop a unified framework for the parameter estimation in nonlocal cell–cell adhesion models directly from individual trajectory data. Building on the microscopic description of cells as interacting stochastic particles, we derive a likelihood functional from the path likelihood of the associated McKean–Vlasov SDE, so that the stochasticity of individual cell trajectories is accounted for explicitly. Replacing the unobserved population by its mean-field density makes this an approximation for finite populations, which becomes exact in the mean-field limit. By exploiting the mean-field limit of this system, the \emph{negative log-likelihood} naturally gives rise to a macroscopic ``error functional" depending only on the population densities evaluated at available trajectories, providing a computationally efficient alternative to purely particle-based formulations---minimizing the negative log-likelihood with respect to changes in a parameter corresponds to maximizing the likelihood of that parameter having given rise to the observed dynamics.

Parameter estimation for interacting particle systems and their macroscopic limits has received growing attention, going back to maximum-likelihood estimation from continuously observed systems \cite{kasonga1990maximum}. 
In \cite{amorino2023parameter}, drift and diffusion parameters are jointly estimated from discrete observations of all $N$ particles via an Euler-type contrast function, with consistency and asymptotic normality as both the number of particles and the number of observation times tend to infinity. 
Nonparametric \cite{della2022nonparametric} and online likelihood-based \cite{sharrock2023online} estimators have also been developed for McKean–Vlasov models, and interaction kernels can be learned nonparametrically from the trajectories of all agents \cite{lu2019nonparametric}.
When only a single particle is observed, \cite{pavliotis2024method} construct martingale estimators based on the mean-field limit.
Closer to our approach, \cite{gomes2019parameter} used the mean-field PDE to evaluate a path likelihood from partial pedestrian trajectories. Here we build on the Bayesian approach proposed in \cite{gomes2019parameter}: we observe only a small number of trajectories and replace the unobserved empirical measure with the solution of the nonlocal PDE system \eqref{eq: cell-cell equation}.

We use a Bayesian framework to perform parameter estimation, and achieve it by sampling from the associated posterior distribution using appropriate Markov Chain Monte Carlo (MCMC) techniques. This hybrid microscopic–macroscopic viewpoint enables robust estimation of key parameters governing attraction, repulsion, and noise, while avoiding the instability and high computational cost typically associated with trajectory-level inverse problems. We further analyze identifiability within this setting, illustrating how parameter recovery depends on the number of observed trajectories and the interaction structure, and is independent of other factors that do not depend on the model, such as the initial guess or parameters in the sampling methodology we will use. Finally, through a series of numerical experiments, we demonstrate that this approach accurately reconstructs adhesion parameters and offers a scalable methodology for calibrating biologically relevant models of collective cell behavior. 

This paper is organized as follows. In Section \ref{sec: 2} we present the microscopic and macroscopic models we consider, including the interaction potentials and the microscopic potential used to model volume exclusion leading to nonlinear diffusion in the PDE system. In Section \ref{sec: parameter estimation} we describe the parameter estimation approach, including the introduction and justification of the negative log-likelihood as an ``error functional". This is followed by the computational approach to our problem, from the generation of trajectories to test our methodology, numerical solution of the PDEs involved, and MCMC sampling algorithm we use in Section \ref{sec: computational methods}. We perform extensive numerical simulations in Section \ref{sec:numerics}, and provide concluding remarks in Section \ref{sec: conclusion}.

\textbf{Notation.} Throughout the paper, the two cell populations are indexed by the subscripts $1$ and $2$ at the macroscopic level, e.g.\ the densities $\rho_1$ and $\rho_2$ and their diffusion coefficients $\Sigma_1, \, \Sigma_2$. Whenever the dependence on the parameters of the solution to the PDE system \eqref{eq: cell-cell equation} needs to be emphasized, we denote the densities by $\rho_1^\theta$ and $\rho_2^\theta$, where the parameter vector given by $\theta$ will be specified below. At the microscopic level, we use ${\bf x}^N$ and ${\bf z}^N$, respectively, to denote the particle trajectories, the associated empirical measures are denoted by $\mu^N_{{\mathbf{x}}}$ and $\mu^N_{{\mathbf{z}}}$, and the diffusion coefficients become $\Sigma_{\mathbf{x}}, \, \Sigma_{\mathbf{z}}$. The trajectories of the McKean-Vlasov particles associated to the macroscopic densities $\rho_1^\theta$ and $\rho_2^\theta$ will be denoted by $X_t$ and $Z_t$ respectively.

\section{Microscopic and macroscopic descriptions}\label{sec: 2}
In this section, we follow a similar modeling framework and physical assumptions introduced in \cite{BCG26,BCM00,carrillo2019population} with the aim of deriving a macroscopic description of cell–cell adhesion. We start by describing the microscopic dynamics underlying this problem, providing the stochastic differential equations (SDEs) that model each trajectory in Section~\ref{subsec: micro}. Then, in Section~\ref{subsec: macro}, we follow the framework in \cite{carrillo2019population} to derive the PDEs corresponding to the mean-field limit of the SDE system in Section~\ref{subsec: micro}.

\subsection{Microscopic model}
\label{subsec: micro}
We consider two types of cells of the same size expressing different levels of adhesiveness.  We denote by $\{ \mathbf{x}_i^N(t)\}$ and $\{ \mathbf{z}_i^N(t)\}$, $i=1,\dots,N$, for $t\geq 0$, the random positions of the nuclei of each of the cells forming the previous two populations in $\mathbb{R}^d$. Cell–cell interactions are modeled through radial pairwise potentials. Specifically, the force exerted by a cell of type $p$ on a cell of type $q$ is described by a radial potential ${W}_{pq}:\ \mathbb{R}^d\to \mathbb{R}$, $p,\ q=1,2$. Volume exclusion effects are incorporated via a purely repulsive potential $M^{\varepsilon}_{pq}:\ \mathbb{R}^d\to \mathbb{R}^+$, which accounts for the finite size of the cells. In particular, the potential $M^{\varepsilon}_{pq}$ converges to a Dirac Delta $\delta_0$ at the origin as $\varepsilon\to 0$, enforcing impenetrability. The parameter $\varepsilon$ is chosen as a function of $N$, typically a power law, called the moderate scaling \cite{BV05,carrillo2025propagation,oelschlager1990large}. In this scaling regime, the repulsive part of the interaction potential given by $M^{\varepsilon}_{pq}$ gets closer and closer to a Dirac Delta at the origin as $N\to\infty$. Following \cite{carrillo2019population}, and denoting by $\widetilde{W}_{pq}=W_{pq}+M_{pq}^{\varepsilon}$ the total interaction term, the variation in time of the random position of the two populations of cells is described by the following system of stochastic differential equations for $\{ \mathbf{x}_i^N(t)\}$ and $\{ \mathbf{z}_i^N(t)\}$, $i=1,\dots,N$ given by
\begin{align}
    \diff \mathbf{x}_i^N= &\,-\frac{1}{N}\Bigl(\sum_{{j=1, i\neq j}}^N\nabla \widetilde{W}_{11}(\bx_i^N-\bx_j^N) + \sum_{j=1}^N\nabla \widetilde{W}_{12}(\bx_i^N-\mathbf{z}_j^N\Bigr)\diff t+\sqrt{2\Sigma_\mathbf{x}}\diff \mathcal{W}_i^\mathbf{x}\ ,\nonumber\\
    \label{eq: traj}
    \\
\diff {\mathbf{z}}_i^N=&\,-\frac{1}{N}\Bigl(\sum_{{j=1, i\neq j}}^N \nabla \widetilde{W}_{22}(\mathbf{z}^N_i-\mathbf{z}^N_j) + \sum_{j=1}^N \nabla \widetilde{W}_{21}(\mathbf{z}^N_i-\mathbf{x}^N_j)\Bigr)\diff t+\sqrt{2\Sigma_\mathbf{z}}\diff \mathcal{W}_i^\mathbf{z}\ .\nonumber
\end{align}
Here, time dependency has been omitted for notational simplicity and $\mathcal{W}_i^{(\cdot)}(t)$ are families of independent Brownian motions which describe the randomness of the cell's movement; the magnitude of this randomness is represented by the covariance matrices $2\Sigma_y$ ($y = \mathbf{x},\mathbf{z}$), which are  $d\times d$ symmetric positive definite matrices.
The specific forms of the attraction-repulsion and volume-exclusion potentials we consider are given by radial functions of the form
\begin{equation}\label{eq: discrete potentials}
    \nabla W_{pq}(x)=w_{pq}'(|{\bf x}|)\frac{{\bf x}}{|{\bf x}|}\,,\qquad M^{\varepsilon}_{pq}(|\mathbf{x}|)=\frac{b_{pq}}{({4\pi\varepsilon^2})^{d/2}} e^{-\frac{|\mathbf{x}|^2}{4\varepsilon^2}}\ .
\end{equation}
Here $'$ denotes derivative with respect to the radial argument, $w_{pq}'(r)$ represents the force in the radial direction, and $w_{pq}:\mathbb{R}_+\to\mathbb{R}$ is a suitable repulsive-attractive interaction kernel defined by 
$$w_{pq}(r)=\begin{cases}
a_{pq}\Bigl((r-\ell_{pq})^2-(R-\ell_{pq})^2\Bigr)\ ,\qquad &0\leq r\leq R\ ,\\
0\ ,\qquad &\textnormal{otherwise}\ ,
\end{cases}$$ 
where $a_{pq}$ is the strength of the interaction, $\ell_{pq}$ is a given radius that acts as a short-range repulsion, while $R$ is the radius for the long-range attraction, see \cite{carrillo2019population,CMSW2025} for related modeling considerations. 

We observe that $M_{pq}^\varepsilon \to b_{pq}\delta_0$ as $\varepsilon \to 0$, where $b_{pq}>0$ quantifies the relative strength of short-range repulsion compared to attractive interactions. Consequently, in the mean-field/moderate scaling limit, i.e. $N\to\infty$ with $\varepsilon:=\varepsilon(N)\to 0$ suitably chosen, $\nabla M_{pq}^\varepsilon * \rho_q \to b_{pq}\nabla \rho_q$, so the short-range repulsive interactions generate a
nonlinear cross-diffusion term for $p\neq q$ in the macroscopic equations. Since the experiments we consider involve cells of the same underlying type, we assume a common short-range repulsion strength $b_{pq} = b$. The total local contribution to the force in both populations is then $b\nabla\rho_1 + b\nabla\rho_2 = b\nabla (\rho_1+\rho_2)$, the nonlinear diffusion term in the system \eqref{main system of 2pop} below. This interaction-induced nonlinear diffusion is distinct from linear diffusion generated by the Brownian terms, whose coefficients are $\Sigma_\mathbf{x}$ and $\Sigma_\mathbf{z}$.

We make the simplifying assumption that $\ell_{pq}=\ell_1$ when $p=q$ and $\ell_{pq}=\ell_2$ when $p\neq q$, i.e., the radius of repulsion only depends on whether the interactions are within the same population or not, a reasonable assumption since cells are from the same species/type, and only differ by their different levels of adhesion. Later, we will assume that $\ell_1$ and $\ell_2$ are the same for ease of presentation; all results would remain as accurate, with a (marginally) higher computational cost. With this notation, the rescaled potential satisfies $\widetilde{W}\simeq W + b\delta_0$ as $\varepsilon\to 0$, and the corresponding mean-field/moderate scaling limit, $N\to\infty$, was rigorously established in \cite{burger2007aggregation,CG26,oelschlager1990large}; see related results in \cite{carrillo2025propagation,CHJ26}.

\subsection{Mean-field limit and macroscopic PDE}\label{subsec: macro}
As we deal with a large number of cells, we can work at the population level, where we model cell population densities rather than individual cells. This will also be an advantage when estimating the parameters of the model.
More precisely, consider the empirical measures of a stochastic process for each population of cells as introduced in \eqref{empirical measure}. 
Noticing that, with this definition of empirical measure, we have
\begin{equation}
    \frac{1}{N}\sum_{{j=1, i\neq j}}^N\nabla {W}(\mathbf{x}_i^N(t)-\mathbf{x}_j^N(t))=\int_{\mathbb{R}^d}\nabla {W}(\mathbf{x}_i^N(t)-y)\diff \mu^{N}_\mathbf{x}(y)=\nabla W*\mu_{\mathbf{x}}^N(\mathbf{x}_i^N(t)),\label{eq: nice trick}
\end{equation}
we can write the system of SDEs \eqref{eq: traj} as 
\begin{equation}
\begin{aligned}
&\diff {\bx}_i^N(t)=-\left(\nabla \widetilde{W}_{11}*\mu_{\mathbf{x}}^{N}+ \nabla \widetilde{W}_{12}*\mu_{\mathbf{z}}^{N}\right)(\bx_i^N(t))\diff t+\sqrt{2\Sigma_\mathbf{x}}\diff \mathcal{W}_i^\mathbf{x}(t)\ ,\\
& \diff {\textbf{z}}_i^N(t)=-\left(\nabla \widetilde{W}_{22}*\mu_{\mathbf{z}}^{N}+ \nabla \widetilde{W}_{21}*\mu_{\mathbf{x}}^{N}\right)(\textbf{z}_i^N(t))\diff t+\sqrt{2\Sigma_\mathbf{z}}\diff \mathcal{W}_i^\mathbf{z}(t)\ .
\label{eq: traj and density}
\end{aligned}
\end{equation}
Following the arguments in \cite{burger2007aggregation,morale2005interacting,oelschlager1990large}, under sufficient regularity on the kernels, which are satisfied for our choice of potentials, the stochastic process of empirical measures $\{\mu^N_y(t),\ t\in\mathbb{R}_+ \}$, for $y = \mathbf{x},\mathbf{z}$, has been shown to converge for $N\to\infty$ and $\varepsilon:=\varepsilon(N)\to 0$, in a suitable sense, to a deterministic process $\{ \mu^\infty_y(t),\ t\in\mathbb{R}_+\}$, whenever $\mu^N_y(0)$ converges, in a suitable sense, to $\mu^\infty_y(0)$. Furthermore, if $\mu^\infty_y(0)$ admits a density with respect to the usual Lebesgue measure in $\mathbb{R}^d$, then for every $t\in\mathbb{R}_+$, $\mu^\infty_y(t)$ admits a density for all times.

Therefore, denoting the two probability densities by $\rho_1$ and $\rho_2$ for the two populations of cells, we can write, in the limit when $N\to\infty$ and $\varepsilon:=\varepsilon(N)\to 0$ suitably chosen in \eqref{eq: traj and density}, the following system of PDEs:
\begin{equation}
\begin{aligned}
     \partial_t \rho_1&=\nabla\cdot\left[\rho_1\nabla\Bigl(b(\rho_1+\rho_2)+ W_{11}*\rho_1+W_{12}*\rho_2\Bigr)+\Sigma_1\nabla\rho_1\right]\ ,\\
    \partial_t \rho_2&=\nabla\cdot\left[\rho_2\nabla\Bigl(b(\rho_1+\rho_2)+ W_{22}*\rho_2+W_{21}*\rho_1\Bigr)+\Sigma_2\nabla\rho_2\right]\ .
\end{aligned}\label{main system of 2pop}
\end{equation}

\subsection{McKean-Vlasov particles}

In Section \ref{sec: parameter estimation}, we make use of the above formalism to write an appropriate likelihood function for the estimation of the parameter vector $\theta=\{a_{pq},\,\ell,\,b\},$ $p,q\in\{1,2\}$. To keep track of the parameter dependence, we write $\rho_1^\theta$ and $\rho_2^\theta$ for the cell densities when appropriate.
Associated with the PDE system \eqref{main system of 2pop}, we consider a representative cell from each population, whose interactions with the remaining cells are described through the macroscopic densities $\rho_1^\theta$ and $\rho_2^\theta$. The corresponding mean-field trajectory dynamics, referred to as the McKean-Vlasov particles from now on, are 
\begin{equation}
\begin{aligned}
    \diff X_t
    &=-G_{1,\theta}[\rho_1^\theta,\rho_2^\theta](X_t,t)\,\diff t
      +\sqrt{2\Sigma_{\mathbf{x}}}\,\diff W_t^{\mathbf{x}},\\
    \diff Z_t
    &=-G_{2,\theta}[\rho_1^\theta,\rho_2^\theta](Z_t,t)\,\diff t
      +\sqrt{2\Sigma_{\mathbf{z}}}\,\diff W_t^{\mathbf{z}}.
    \label{eq:mean-field-tagged-particles}
\end{aligned}
\end{equation}
Here, we have defined the macroscopic operators 
\begin{align}
    G_{1,\theta}[\rho_1,\rho_2](x,t)
    &:={}
    b\nabla(\rho_1+\rho_2)(x,t)
    +(\nabla W_{11}^\theta*\rho_1)(x,t)
    +(\nabla W_{12}^\theta*\rho_2)(x,t),
    \label{eq:force-population-1}\\
    G_{2,\theta}[\rho_1,\rho_2](z,t)
    &:={}
    b\nabla(\rho_1+\rho_2)(z,t)
    +(\nabla W_{22}^\theta*\rho_2)(z,t)
    +(\nabla W_{21}^\theta*\rho_1)(z,t),
    \label{eq:force-population-2}
\end{align}
for ease of notation. The mean-field/moderate scaling limit is rigorously shown by proving that the error between the trajectories of the particles in the microscopic model \eqref{eq: traj} and the McKean-Vlasov particles \eqref{eq:mean-field-tagged-particles} tends to 0 in suitable norms as $N\to\infty$ and $\varepsilon:=\varepsilon(N)\to 0$ suitably chosen; see \cite{burger2007aggregation,morale2005interacting,oelschlager1990large,sznitman2006topics} for further details.

\section{Partial-data parameter estimation}\label{sec: parameter estimation}

In this section, we outline the framework we will use for the estimation of the parameter vector $\theta=\{a_{pq},\,\ell,\,b\},$ $p,q\in\{1,2\}$, from a finite collection of observed cell trajectories. The microscopic model \eqref{eq: traj} in Section~\ref{subsec: micro} is stochastic, whereas its mean-field limit provides deterministic population densities through system~\eqref{main system of 2pop}. Our inference procedure combines these two descriptions: the observed trajectories provide individual-level data, while the macroscopic densities are used to approximate the interaction forces generated by the unobserved cells.
Note that the Brownian terms in~\eqref{eq: traj} represent unresolved variability in the motion of individual cells that is not captured by the deterministic interaction forces. They therefore describe process noise at the microscopic level, rather than error in the recorded cell positions. This distinction is important: measurement error, if present, would require a separate observation model relating the latent cell positions to the recorded data. We assume throughout that the diffusion matrices $\Sigma_{\mathbf{x}}$ and $\Sigma_{\mathbf{z}}$ are known, symmetric and positive definite, and do not depend on $\theta$ -- the diffusion coefficients $\Sigma$ can be recovered using quadratic variation, and so this is not a strong assumption. With the convention used in~\eqref{eq: traj}, the covariance of a Brownian increment over a time interval of length $\Delta t$ is $2\Sigma_{\mathbf{x}}\Delta t$ or $2\Sigma_{\mathbf{z}}\Delta t$, respectively.

We adopt a Bayesian approach based on sampling from the posterior distribution, which we will describe in Section~\ref{sec: computational methods}. The principal aim of this section is to construct the likelihood of the observed paths, which is crucial when defining the posterior distribution. For clarity, we first give the argument for a generic diffusion and then apply it to the two-population model. 
Let $X_t\in\mathbb{R}^d$ satisfy
\begin{equation}
    \diff X_t=f_\theta(X_t,t)\,\diff t+\sqrt{2\Sigma}\,\diff W_t,
    \label{eq:generic-diffusion}
\end{equation}
where $\Sigma$ is symmetric and positive definite. A formal least-squares comparison between an observed path $X^*$ and the model drift would involve
\[
    \int_0^T
    \left|\dot X_t^*-f_\theta(X_t^*,t)\right|_\Sigma^2\,\diff t,
    \qquad \text{ where } \qquad 
    |v|_\Sigma^2:=v^\top\Sigma^{-1}v.
\]
However, because of properties of the Brownian motion, this expression is not well defined for a diffusion path, since Brownian sample paths are almost surely nowhere differentiable. The appropriate replacement, as was done in \cite{gomes2019parameter}, is the path likelihood associated with~\eqref{eq:generic-diffusion}.

To motivate the derivation of the likelihood function, suppose that the path is observed at times $t_k=k\Delta t$. The Euler--Maruyama increment model is
\[
    \Delta X_k:=X_{t_{k+1}}-X_{t_k}
    \approx f_\theta(X_{t_k},t_k)\Delta t
    +\sqrt{2\Sigma\Delta t}\,\xi_k,
    \qquad \text{ with } \qquad \xi_k\sim\mathcal N(0,I).
\]
Up to terms independent of $\theta$, the corresponding negative log-likelihood is
\begin{align*}
    \sum_k\frac{1}{4\Delta t}
    \left|\Delta X_k-f_\theta(X_{t_k},t_k)\Delta t\right|_\Sigma^2
    \equiv
    \sum_k\left[
        \frac14|f_\theta(X_{t_k},t_k)|_\Sigma^2\Delta t
        -\frac12\left\langle
            f_\theta(X_{t_k},t_k),\Delta X_k
        \right\rangle_\Sigma
    \right],
\end{align*}
where, using the same notation as before, $    \langle u,v\rangle_\Sigma:=u^\top\Sigma^{-1}v$.

Although the omitted data-only term does not have a finite continuous-time limit, the parameter-dependent part does. Under usual absolute-continuity and integrability assumptions, Girsanov's theorem \cite{oksendal2013stochastic} gives the negative log-likelihood of the continuously observed path, relative to the corresponding zero-drift diffusion, as
\begin{equation}
    \Psi(\theta;X^*)
    =\frac14\int_0^T|f_\theta(X_t^*,t)|_\Sigma^2\,\diff t
    -\frac12\int_0^T
    \left\langle f_\theta(X_t^*,t),\diff X_t^*\right\rangle_\Sigma,
    \label{eq:generic-negative-log-likelihood}
\end{equation}
up to a constant independent of $\theta$. It is important to note that the second term is an It\^o integral, and consequently, when only discrete observations are available, it is approximated using left-endpoint evaluations. We will provide more detail on the numerical approximations in Section~\ref{sec: computational methods}.

We now apply~\eqref{eq:generic-negative-log-likelihood} to the two-population model. Recall that the parameter $b$ is encoded in the short-range components $M^\varepsilon$ of the microscopic potentials $\widetilde{W}_{pq}$. In the local limit, these contributions yield the term $b\nabla(\rho_1+\rho_2)$ in the macroscopic equations.
We consider a representative cell from each population, whose interactions with the remaining cells are described through the macroscopic densities by using the McKean-Vlasov particles \eqref{eq:mean-field-tagged-particles}. These McKean-Vlasov particles describe the population specific dynamics of a representative cell and are applied to each observed trajectory from the corresponding population. As mentioned earlier, $\rho_1^\theta$ and $\rho_2^\theta$ denote the solution of~\eqref{main system of 2pop} for the proposed parameter value $\theta$, with prescribed initial data. This notation emphasizes that the density-dependent forces must be recomputed as $\theta$ varies. Equivalently, before taking the local limit $\varepsilon\to0$, one may formulate the likelihood using the convolutions with $\widetilde W_{pq}^\theta$ directly.

Let $\mathcal I_x$ and $\mathcal I_z$ index the observed trajectories from populations $\mathbf{x}$ and $\mathbf{z}$, respectively. Applying~\eqref{eq:generic-negative-log-likelihood} with drifts $-G_{1,\theta}$ and $-G_{2,\theta}$ as defined in \eqref{eq:force-population-1}-\eqref{eq:force-population-2} gives the joint negative log-likelihood
\begin{align}
    \Psi_J(\theta) = 
    &\sum_{i\in I_x}\Big[\tfrac14\!\int_0^T\!|G_1(\mathbf{x}_i^*)|^2_{\Sigma_x}dt+\tfrac12\!\int_0^T\!\langle G_1(\mathbf{x}_i^*),d\mathbf{x}_i^*\rangle_{\Sigma_x}\Big]    \notag\\
 &+\sum_{i\in I_z}\Big[\tfrac14\!\int_0^T\!|G_2(\mathbf{z}_i^*)|^2_{\Sigma_z}dt+\tfrac12\!\int_0^T\!\langle G_2(\mathbf{z}_i^*),d\mathbf{z}_i^*\rangle_{\Sigma_z}\Big].
    \label{eq:likelihoodfinal-revised}
\end{align}
The positive signs in the stochastic-integral terms arise because the drifts in~\eqref{eq:mean-field-tagged-particles} are $-G_{1,\theta}$ and $-G_{2,\theta}$. For observations at times $t_k$, the integrals in~\eqref{eq:likelihoodfinal-revised} are evaluated as
\begin{align*}
    \int_0^T|G_{p,\theta}[\rho_1^\theta,\rho_2^\theta](Y_t,t)|_{\Sigma}^2\,\diff t
    &\approx
    \sum_k |G_{p,\theta}[\rho_1^\theta,\rho_2^\theta](Y_{t_k},t_k)|_{\Sigma}^2\Delta t,\\
    \int_0^T\langle G_{p,\theta}[\rho_1^\theta,\rho_2^\theta](Y_t,t),\diff Y_t\rangle_{\Sigma}
    &\approx
    \sum_k\left\langle
        G_{p,\theta}[\rho_1^\theta,\rho_2^\theta](Y_{t_k},t_k),
        Y_{t_{k+1}}-Y_{t_k}
    \right\rangle_{\Sigma},
\end{align*}
for $p=1,2$. Minimizing~\eqref{eq:likelihoodfinal-revised} over the admissible parameter set gives the maximum-likelihood estimator. In the Bayesian formulation, the posterior density is
\begin{equation}
    \pi(\theta\mid\mathcal D)
    \propto
    \exp\bigl(-\Psi_J(\theta)\bigr)\,
    \pi_0(\theta)\,\mathbf 1_{\Theta_+}(\theta),
    \label{eq:posterior-positive-parameters}
\end{equation}
where $\mathcal D$ denotes the observed trajectories, $\pi_0$ is the Gaussian prior density, and $\Theta_+$ is the admissible set on which the parameters required by the model are strictly positive. In our MCMC implementation, proposals outside $\Theta_+$ are assigned zero posterior probability and are therefore rejected. A MAP estimator, equivalently, minimizes
 $   \Psi_J(\theta)-\log\pi_0(\theta)$ over the admissible set $\Theta_+$.

The sum in~\eqref{eq:likelihoodfinal-revised} is an exact product likelihood when the observed paths are independent realizations of the mean-field particle processes. If several trajectories are obtained from the same finite interacting-particle realization, they are not exactly independent; in that case,~\eqref{eq:likelihoodfinal-revised} should be interpreted as a composite likelihood, or justified through the relevant mean-field and propagation-of-chaos approximation. Using several trajectories increases the information available when each path can only be observed over a finite time interval.

%%%%%%%%%%%%%%%%%%%%%%%%%%%%%%%%%%%%%%%%%%%%%%%%%%%%%%%%%%%%%%%%%%%%%%

\section{Computational methods}\label{sec: computational methods}

In this section, we start by describing the numerical methods used to solve the PDE system \eqref{main system of 2pop} in Section \ref{subsec: PDEnum} and to generate the trajectories given by \eqref{eq: traj} in Section \ref{subsec: SDEnum}. We then introduce the numerical discretization of the negative log-likelihood functional \eqref{eq:likelihoodfinal-revised} in Section~\ref{subsec: LLnum}. Finally, we describe the sampling algorithm used for the parameter estimation in Section~\ref{subsec: MCMC}. For simplicity and clarity of notation, all the methods will be described in the case of one population and in one spatial dimension---the two-population case, and higher dimensional case, are simple generalizations, with only small differences in notation and more corresponding equations.

\subsection{Numerical solution for the system of PDEs }\label{subsec: PDEnum}
We use a fully discretized scheme for the system \eqref{main system of 2pop} in one spatial dimension.   We consider a computational domain $\Omega=[-L,L]$ for $L>0$. The domain is divided into $K$ equally spaced cells $C_r=\left[x_{r-\frac{1}{2}},x_{r+\frac{1}{2}}\right]$ of size $\Delta x=2L/K$. We also consider $t\in [0,T]$ where $t_m=m\Delta t$ for $m\geq 0$ and then $M=T/\Delta t$. Therefore, a uniformly distributed mesh is applied with $t_m=m\Delta t$ and  $x_r=-L+\left(r-\frac12\right)\Delta x$ where $m = 1,\dots,M$ and $r=1,\dots, K$.  

The numerical approximation of the unknown function $\rho(t,x)$ is defined by $\rho_r^m\approx\rho(t_m,x_r)$. We numerically solve \eqref{main system of 2pop} using a semi-discrete (discrete in space only) second-order finite volume scheme as presented in \cite{carrillo2015finite}. This scheme uses a third-order, strong stability-preserving Runge-Kutta ODE solver \cite{gottlieb2001strong}---this is a time integration scheme that can be written as a convex combination of forward Euler steps and therefore preserves the same stability properties (such as positivity or boundedness of the solution) as the forward Euler discretization under an appropriate CFL condition. This scheme has been widely used in general classes of aggregation-diffusion equations and systems with gradient flow structure due to its structure preserving properties, see \cite{BCH1,BCH2} and \cite{CEMT25} for their use in inverse problems to learn the interaction potential by optimization methods.
For the sake of completeness, we give a short description of the numerical scheme here.
We introduce the discrete version of the velocity field at the cell interfaces by 
\begin{align*}
u_{r+\frac{1}{2}}=\frac{a_{r+1}-a_r)}{\Delta x}\quad \mbox{ with } \quad a_r= -\Sigma \log \rho_r {-b\rho_r}
-\sum_{k=1}^KW_{r-k}\rho_k\Delta x\,,\, 
\end{align*}
for $r = 1,\dots,K-1$, where the last term is the approximation of the convolution $W*\rho$. The densities being initialized positive everywhere lead to positive approximate density values for all times, a discrete signature of the regularizing effect of the linear diffusion. Then we have, for the cell population
\begin{equation*}
\frac{d\rho_r}{dt}=-\frac{F_{r+\frac{1}{2}}(t)-F_{r-\frac{1}{2}}(t)}{\Delta x} \quad \mbox{ with } \quad
F_{r+\frac{1}{2}}=\Bigl(u_{r+\frac{1}{2}}\Bigr)^+\rho_r+\Bigl(u_{r+\frac{1}{2}}\Bigr)^-\rho_{r+1}\,.
\end{equation*}
with $( u)^+=\max(u,0)$ and $( u)^-=\min(u,0)$.
Since this finite volume scheme is obtained by integrating equations \eqref{main system of 2pop} over each cell, it is easily generalized to higher dimensions where, in the 2D case,  the velocity field is computed over squared cells. We consider no-flux boundary conditions.

\subsection{Trajectory generation} \label{subsec: SDEnum}

We generate synthetic trajectory data by simulating the full interacting-particle system~\eqref{eq: traj} using the Euler--Maruyama method~\cite{higham2001algorithmic}. At each time step, the drift of every cell is computed from its pairwise, one-to-one interactions with the other cells. Equivalently, these interaction sums may be written as convolutions against the empirical measures $\mu_{\mathbf{x}}^N$ and $\mu_{\mathbf{z}}^N$, as in~\eqref{eq: traj and density}. Thus, the empirical measures of the finite particle system, rather than the deterministic PDE densities, are used to advance the trajectories. To generate trajectories satisfying the McKean-Vlasov equation~\eqref{eq:mean-field-tagged-particles}, we proceed in the same way, but instead of using binary interactions, we interpolate the solution of the PDE~\eqref{main system of 2pop} into the trajectories and compute the convolution using~\eqref{discrete conv} below.

The number of cells $N$ is chosen sufficiently large that the empirical densities provide an accurate approximation of the mean-field limit. The numbers of trajectories retained as observations, denoted by $J_x=|\mathcal I_x|$ and $J_z=|\mathcal I_z|$, are conceptually distinct from $N$: increasing $N$ improves the mean-field approximation, whereas increasing $J_x$ and $J_z$ increases the amount of trajectory data available for parameter inference. When several retained trajectories are taken from the same particle-system realization, they are not exactly independent, as noted above.

We verify the mean-field approximation by comparing the empirical densities obtained from the interacting-particle system~\eqref{eq: traj} and from the McKean-Vlasov system~\eqref{eq:mean-field-tagged-particles} with the solutions of the macroscopic PDE system~\eqref{main system of 2pop}; see Figure~\ref{fig:onepop} for this comparison at the final time-step of the evolution, and the supplementary material provided in \cite{Estrada2026data}. The PDE densities are therefore used for this validation and, subsequently, to evaluate the parameter-dependent force fields in the likelihood, but they are not used to generate the synthetic trajectories.

\subsection{Discrete negative log-likelihood function}\label{subsec: LLnum}

We now describe the numerical approximation of~\eqref{eq:likelihoodfinal-revised}. For simplicity, we present the spatial discretization in one dimension. For a grid function $\rho^m_r = \rho(x_r,t_m)$, the convolution with a potential $W$ is approximated by 
\begin{equation}
    (W*\rho^m)_r
    \approx
    \sum_k W(x_r-x_k)\rho_k^m\Delta x
    =\sum_k W_{r-k}\rho_k^m\Delta x,
    \label{discrete conv}
\end{equation}
where the sum is restricted to the support of $W$ when the potential is compactly supported. For each proposed parameter value $\theta$, we solve~\eqref{main system of 2pop} and denote the numerical densities at time $t_m$ by $\rho_{1,r}^m(\theta)$ and $\rho_{2,r}^m(\theta)$. We define
\begin{align}
    G_{1,r}^m(\theta)
    &:={}
    bD_x\bigl(\rho_1^m(\theta)+\rho_2^m(\theta)\bigr)_r
    +D_x\bigl(W_{11}^\theta*\rho_1^m(\theta)\bigr)_r
    +D_x\bigl(W_{12}^\theta*\rho_2^m(\theta)\bigr)_r,
    \label{eq:discrete-force-1}\\
    G_{2,r}^m(\theta)
    &:={}
    bD_x\bigl(\rho_1^m(\theta)+\rho_2^m(\theta)\bigr)_r
    +D_x\bigl(W_{22}^\theta*\rho_2^m(\theta)\bigr)_r
    +D_x\bigl(W_{21}^\theta*\rho_1^m(\theta)\bigr)_r.
    \label{eq:discrete-force-2}
\end{align}
These quantities are computed on the spatial grid and then interpolated to the observed cell positions. We denote the resulting interpolants by $\widehat G_{1,\theta}^m(x)$ and $\widehat G_{2,\theta}^m(z)$.

Define the observed trajectory increments
\[
    \Delta\mathbf{x}_{i,m}^*
    :=\mathbf{x}_i^*(t_{m+1})-\mathbf{x}_i^*(t_m),
    \qquad
    \Delta\mathbf{z}_{i,m}^*
    :=\mathbf{z}_i^*(t_{m+1})-\mathbf{z}_i^*(t_m).
\]
Using left-endpoint evaluations, as required by the It\^o interpretation of the stochastic integrals in the negative log-likelihood function, the discrete version of \eqref{eq:likelihoodfinal-revised} reads
\begin{align}
    \Psi_J^K(\theta)
    ={}&
    \sum_{i\in\mathcal I_x}\sum_{m=0}^{M-1}
    \left[
        \frac14
        \left|
        \widehat G_{1,\theta}^m(\mathbf{x}_i^*(t_m))
        \right|_{\Sigma_{\mathbf{x}}}^2\Delta t
        +\frac12
        \left\langle
        \widehat G_{1,\theta}^m(\mathbf{x}_i^*(t_m)),
        \Delta\mathbf{x}_{i,m}^*
        \right\rangle_{\Sigma_{\mathbf{x}}}
    \right]
    \notag\\
    &+
    \sum_{i\in\mathcal I_z}\sum_{m=0}^{M-1}
    \left[
        \frac14
        \left|
        \widehat G_{2,\theta}^m(\mathbf{z}_i^*(t_m))
        \right|_{\Sigma_{\mathbf{z}}}^2\Delta t
        +\frac12
        \left\langle
        \widehat G_{2,\theta}^m(\mathbf{z}_i^*(t_m)),
        \Delta\mathbf{z}_{i,m}^*
        \right\rangle_{\Sigma_{\mathbf{z}}}
    \right].
    \label{eq:discrete-joint-likelihood}
\end{align}
The superscript $K$ indicates the spatial discretization or convolution truncation used in the numerical approximation, and the subscript $J = J_x+J_z$ represents the number of trajectories used. If only one population is observed, the corresponding sum for the other population is omitted.

\begin{remark}
Note that equation \eqref{eq:discrete-joint-likelihood} gives the exact transition density of the Euler–Maruyama scheme with time step $\Delta t$. Since the synthetic trajectories we use for the numerical experiments provided in Section~\ref{sec:numerics} are generated with the same time-step, the time discretization of the likelihood introduces no additional error in our experiments. In reality, data observed from experiments would be observed at coarser intervals, and so having a different time step in \eqref{eq:discrete-joint-likelihood} to that of the trajectories would incur a discretization bias of order $\Delta t$. Its size could be assessed by generating synthetic data on a finer time grid and subsampling, and reduced by higher-order approximations of the transition density.
\end{remark}

\subsection{The posterior distribution and sampling methodology}\label{subsec: MCMC}

Let $\mathcal D$ denote the observed trajectory data from both populations. We combine the likelihood with a Gaussian prior having mean $\theta^*$ and covariance matrix $C$, and restrict the posterior to the admissible parameter set 
\(
    \Theta_+:=(0,\infty)^P,
\) where $P$ is the number of parameters.
The posterior density is therefore, up to a normalization constant independent of $\theta$,
\begin{equation}
    \pi(\theta\mid\mathcal D)
    \propto
    \exp\left[-\Psi_J^K(\theta;\mathcal D)
    -\frac12|\theta-\theta^*|_C^2\right]
    \mathds{1}_{\Theta_+}(\theta),
     \text{ where } 
    |v|_C^2:=v^\top C^{-1}v.
    \label{eq:posterior}
\end{equation}
Here, the Gaussian factor specifies the prior distribution within the admissible region for each parameter, while the indicator assigns zero posterior density to parameter values outside $\Theta_+$. In the MCMC implementation, this constraint is enforced by rejecting inadmissible proposals.

To sample from~\eqref{eq:posterior}, we use the preconditioned Crank--Nicolson (pCN) method described in~\cite{cotter2013mcmc}. The pCN proposal is reversible with respect to the Gaussian prior, so the Gaussian prior density cancels from the Metropolis--Hastings acceptance ratio. The method is derivative-free and therefore avoids the need to differentiate the PDE solution and the resulting likelihood with respect to the parameters.

Starting from an initial value $\theta_0\in\Theta_+$, at iteration $k$ we proceed as follows:
\begin{itemize}
    \item[\textbf{Step 1}] Draw $\xi_k\sim\mathcal N(0,C)$ and propose
    \[
        \varphi_k
        =\theta^*+\sqrt{1-\beta^2}(\theta_k-\theta^*)+\beta\xi_k,
        \qquad 0<\beta\leq1.
    \]

    \item[\textbf{Step 2}] If $\varphi_k\notin\Theta_+$, reject the proposal immediately and set $\theta_{k+1}=\theta_k$.

    \item[\textbf{Step 3}] If $\varphi_k\in\Theta_+$, solve the PDE system~\eqref{main system of 2pop} using $\theta=\varphi_k$, construct the discrete drift terms~\eqref{eq:discrete-force-1}--\eqref{eq:discrete-force-2}, interpolate them along the observed trajectories, and compute $\Psi_J^K(\varphi_k;\mathcal D)$.

    \item[\textbf{Step 4}] Accept the proposal with probability
    \[
        \alpha(\theta_k,\varphi_k)
        =\min\left\{1,
        \exp\left[
            \Psi_J^K(\theta_k;\mathcal D)
            -\Psi_J^K(\varphi_k;\mathcal D)
        \right]
        \right\}.
    \]
    If the proposal is accepted, set $\theta_{k+1}=\varphi_k$; otherwise set $\theta_{k+1}=\theta_k$.
\end{itemize}
The value $\Psi_J^K(\theta_k;\mathcal D)$ is stored from the previous iteration, so only one new PDE solve is required for each admissible proposal. In particular, an admissible proposal with
\(
    \Psi_J^K(\varphi_k;\mathcal D)
    \leq
    \Psi_J^K(\theta_k;\mathcal D)
\)
is always accepted.

\section{Numerical results}
\label{sec:numerics}
We now present numerical results to validate our proposed methodology. We will start with the simpler example of one population to demonstrate the methodology works in this case---this is similar to the case considered in \cite{gomes2019parameter}, and therefore it is expected to work, but the more complicated drift function involving a nonlocal term warrants confirmation. We then move on to the two-population case, which is the focus of this paper.

\begin{figure}[!h]
\centering

\includegraphics[width=0.45\linewidth]{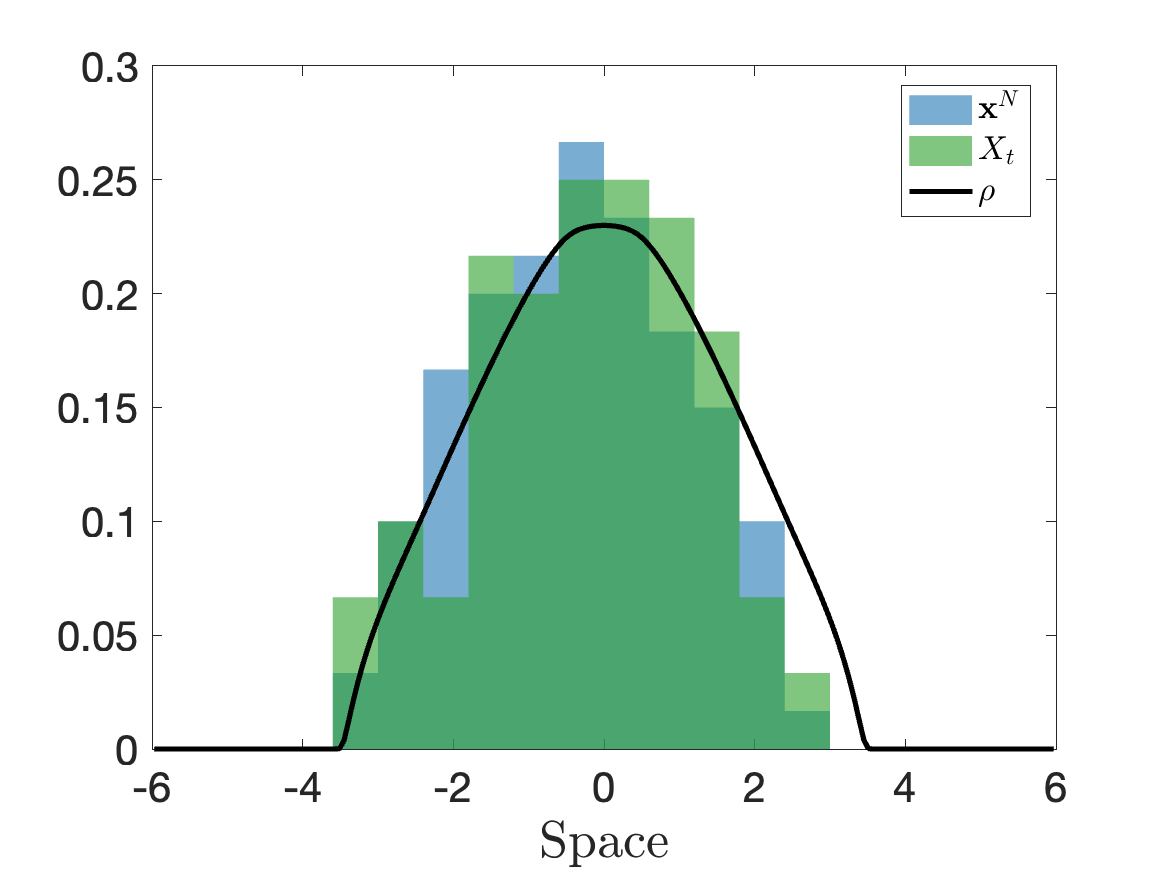}
\includegraphics[width=0.43\linewidth]{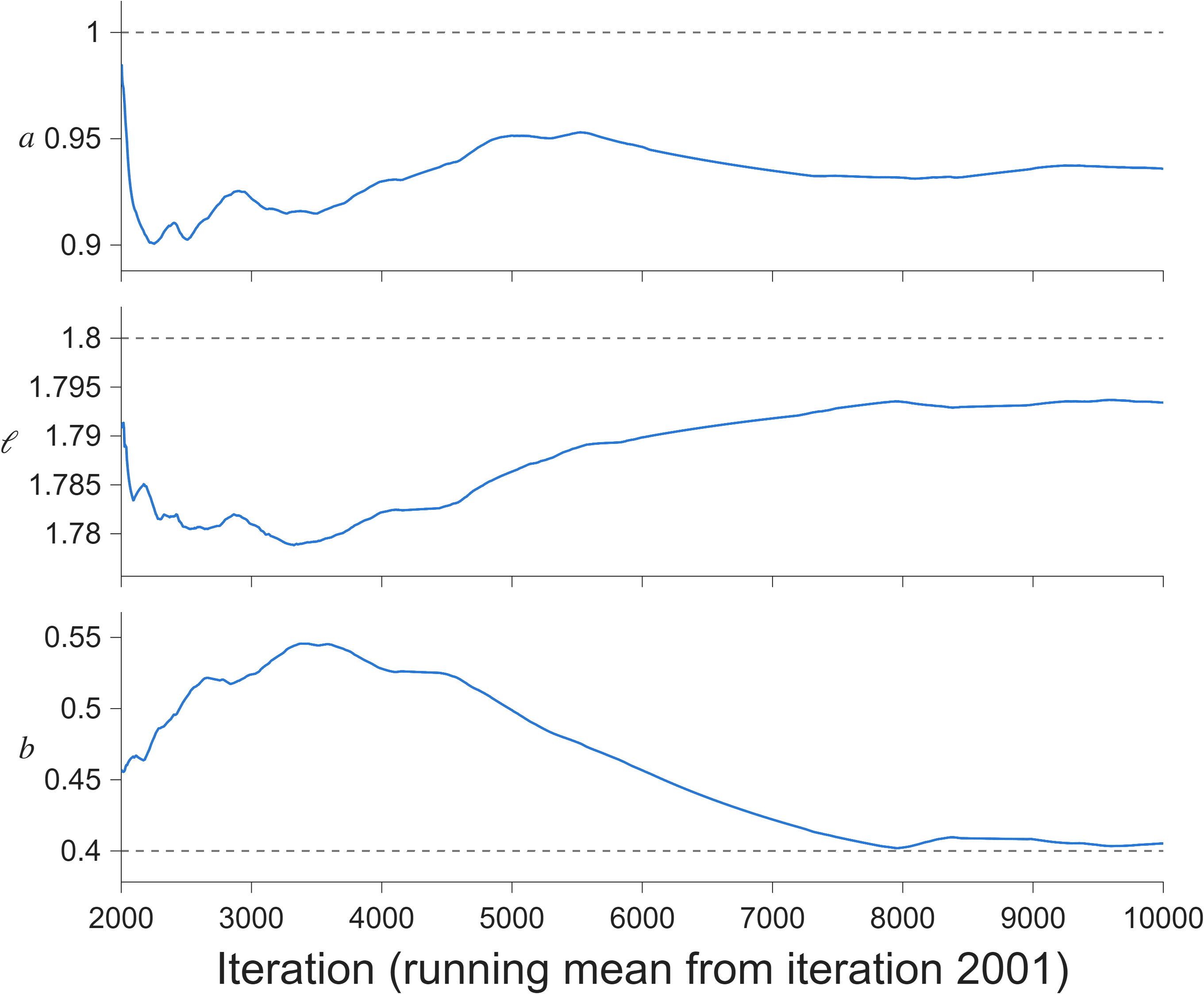}

\includegraphics[width=0.5\linewidth]{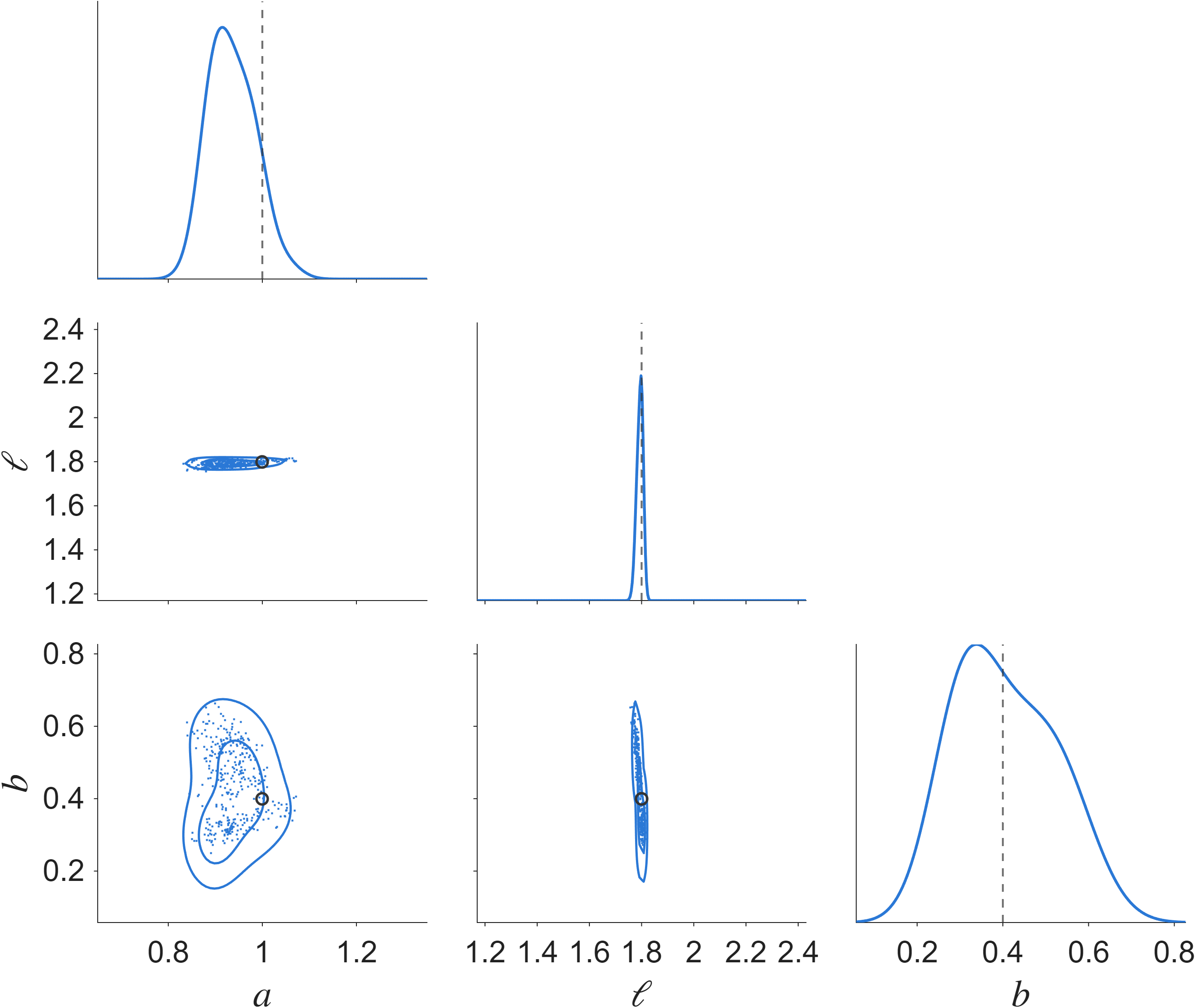}
    
    \label{fig:example1results}
    \caption{Left: Comparison between the trajectories generated using equation~\eqref{eq: onepop2}, $\mathbf{x}^{N}$ (blue), the trajectories of the McKean-Vlasov particles $X_t$ from equation~\eqref{eq:mean-field-tagged-particles}(green), and the solution $\rho^\theta$ of the PDE at time $T=50$ (solid line). Right: Running mean of the posterior distribution (solid lines) compared with their true values (dashed lines) for the three parameters of interest. 
    Bottom: corner plot for the posterior distributions with $\beta = 0.05$ and other parameters reported in the text. All axes except for $b$ range within the true value $\pm 35\%$.
    }\label{fig:onepop}
\end{figure}

\paragraph{Example 1 (Nonlinear diffusion and Brownian noise)}
In this first example, we have only one population $\rho$, and we introduce nonlinear diffusion described by the  purely repulsive potential \eqref{eq: discrete potentials} where
\[
M^{\varepsilon}(|\mathbf{x}|)=\frac{b}{(4\pi \varepsilon^2)^{1/2}}e^{-\frac{|\mathbf{x}|^2}{4\varepsilon^2}}\ .
\]
 The particle trajectories are given by
\begin{equation}\label{eq: onepop2}
\diff{\mathbf{x}}_i^N(t)=-\frac{1}{N}\sum_{{j=1, i\neq j}}^N \nabla   (W+M^{\varepsilon})(\mathbf{x}_i^N(t)-\mathbf{x}_j^N(t))\diff t+\sqrt{2\Sigma}\diff \mathcal{W}_i(t)\ ,
\end{equation}
and the corresponding mean-field/moderate limit PDE is $\partial_t\rho=\Sigma\Delta\rho+\nabla\cdot(\rho\nabla(b\rho+ W*\rho))$.
Let us recall that
 we aim to estimate $\theta=\{a,\ \ell,\ b\}$. For this example, we simulated $N = 100$ trajectories using the parameters in Table \ref{t:example 2}. {Since the moderate-scaling theory only prescribes how fast $\varepsilon(N) \to 0$ as $N \to\infty$, but not a value for finite $N$, we chose $\varepsilon$ empirically: small relative to $\ell$, and such that the particle simulations agree with the PDE solution (Figure~\ref{fig:onepop}).} Initial positions of each trajectory were sampled from a normal distribution with mean $0$ and variance $0.1$. For each iteration of the MCMC methodology, the PDE solution was initialised as the density of the same Gaussian distribution, and used the discretization parameters in Table~\ref{t:example 2}. 

\begin{table}[h!]
\centering
\begin{tabular}{| c | c | c | c | c | c | c | c | c | c |}
\hline 
 $\Delta t$ & $\Delta x$ & \begin{tabular}{c}
      Time\\ domain
    \end{tabular} & \begin{tabular}{c}
      Spatial\\ domain
    \end{tabular} &  $a$ & $\ell$ & $\Sigma$ & $b$ & $\varepsilon$  & $R$  \\ 
\hline 
 $10^{-2}$ & $ 2\cdot 10^{-2}$ &$[0,50]$ & $[-6,6]$ &   $1$ & $1.8$ & $0.05$ & $0.4$ & $2.08\cdot 10^{-2}$ & $3$\\
\hline
\end{tabular}
\caption{\textmd{{Simulation parameters for the one population case.}}}
\label{t:example 2}
\end{table}
 In Figure~\ref{fig:onepop}, we first present the validation of our trajectory generation method by comparing the histogram of the position of each cell at the final time $T=50$ for (i) the particle trajectories generated using equation \eqref{eq: onepop2} (blue histogram), (ii) the McKean-Vlasov trajectories generated using the analogous of \eqref{eq:mean-field-tagged-particles} for one population (green histogram), and the solution of the PDE at the final time (black line), with excellent agreement. This agreement is visible throughout the whole time evolution, as can be seen in \cite{Estrada2026data}.

In the right panel, we plot the results of the parameter estimation methodology for this case. The true parameters, as well as simulation parameters, are given in Table~\ref{t:example 2}, and the initial guesses were the same as the prior means: $a = 2, \, \ell = 1.5, \, b = 1$. We used $\beta = 0.05$ and the prior distribution was a Gaussian with means reported above and covariance matrix $C = \operatorname{diag}(0.1, \, 0.1, \, 0.1)$. The panel shows the running mean of the posterior distribution of the parameters of interest, $(a,\ell,b)$, as a function of the number of iterations, after a burn-in of $2{,}000$ iterations, which was chosen by examining the trace plots and running means. The total number of iterations was $10{,}000$. Solid lines are the means of the posterior distribution, while dashed lines represent the true values of the parameters for the trajectories we generated. We observe excellent agreement. For further demonstration of the methodology, we plot the pairwise marginals of the posterior distribution, as well as smoothed densities of each posterior marginal, in a corner plot in the bottom of Figure~\ref{fig:onepop}: the diagonal panels include the smoothed density of the marginal of the posterior distribution for each of the parameters, while the off-diagonal panels include plots of the pairwise marginals---for example, panel (1,2) has the marginal distribution for $(a,\ell)$, and similarly in the other cases. In these panels, the true value of the two relevant parameters is marked with a black circle, and contour lines enclose $50\%$ and $90\%$ of the posterior mass. As before, we can observe convergence to the true value of the parameters, and this is complemented by observing the concentrated posterior distributions, showing low uncertainty in the estimates. However, we do observe that the posterior distribution of the $b$ parameter is stretched, showing that this parameter is likely harder to be identified from this data. This is plausibly due to the local and density-dependent nature of the nonlinear diffusion term: its effect is strongest only in regions of high cell density.

To analyse this behaviour, we evaluated the performance of the estimation algorithm for other values of $b$, while keeping $a$ and $\ell$ fixed. All the results are summarized in Table \ref{tab:onepop}. The associated posterior mean results and corner plots are provided as supplemental material in \cite{Estrada2026data}. The results are consistent with our earlier observations: $a$ and $\ell$ are accurately estimated, with $b$ having by far the largest error and a stretched posterior distribution.

\begin{table}[h!]
\centering
\small
\begin{tabular}{cccccc}
\toprule
Parameter & True value & Prior mean & Estimated values & $\beta$ & Accepted  \\
\midrule
$(a,\ \ell,\ b)$ & $(1.0,\ 1.8,\ 0.1)$ & $(2.0,\ 1.0,\ 0.5)$  & $(1.203,\ 1.813,\ 0.056)$ & 0.1 & 1031  \\
 & $(1.0,\ 1.8,\ 0.4)$ & $(2.0,\ 1.5,\ 1.0)$ & $(0.935,\ 1.793,\ 0.405)$  & $0.05$ & 923 \\
 & $(1.0,\ 1.8,\ 0.6)$ & $(2.0,\ 1.0,\ 1.5)$ & $(0.925,\ 1.791,\ 0.378)$  & $0.1$ & 3389 \\
\bottomrule
\end{tabular}
\caption{Posterior means (estimated values) for the one-population case for numerical experiments varying the true values of $b$.}
\label{tab:onepop}
\end{table}

\paragraph{{Example 2 (Two-cell population)}}
For this example, as stated earlier, we assume that the nonlinear diffusion coefficient $b$, is the same for all populations, and we make the additional assumption that the values of $\ell$ are the same, regardless of whether the interaction is within the same population or with the other population---this is for visualization purposes, as adding one more parameter would not make the problem significantly harder. We also assume that we know the diffusion coefficients $\Sigma$. 
We then wish to estimate the parameters  $\theta=\{a_{11},\ a_{22},\ a_{12}, \ a_{21},\ \ell,\ b \}$.

\begin{remark}
We remark that we also could, like we did for $\ell$, have assumed that $a_{12} = a_{21}$, reducing the number of parameters to estimate to $5$ instead of $6$. We have also performed numerical simulations to this end, and noting that both the results and computational cost were not significantly improved, we chose to keep the number of parameters fixed at $6$. This allows us to explore how accurate the assumption $a_{12}=a_{21}$ is in the parameter space and how flat the loss function is on this constraint.
\end{remark}

Following \cite{carrillo2019population}, we analyze four different cases corresponding to different values of the parameters: Case A describes complete segregation between the two species, Case B describes a bidirectional invasion of one species over the other, in Case C, we represent one species pushing the other and invading without mixing, and finally, Case D describes an asymmetric invasion. We generated a set of $N=100$ trajectories for each population, for each case. In each case, trajectories were sampled from a Gaussian distribution with mean $m_\mathbf{x} = -0.5, \, m_\mathbf{z} = 0.5$ and standard deviation $0.1$, and the solutions to the PDE in each iteration were initialized as the density of the same probability distribution. The relevant parameters for each case are given in Table~\ref{t:example 3} for discretization-relevant parameters, and Table~\ref{table two cell parameters} for each specific case.

\begin{table}[h!]
\centering
\begin{tabular}{| c | c | c | c | c | c | c |}
\hline 
 $\Delta t$ & $\Delta x$ & Time domain  & Spatial domain & $\Sigma$ & $\varepsilon$  & $R$  \\ 
\hline 
 $10^{-2}$ & $ 10^{-2}$ &$[0,1]$ & $[-1,1]$ &  $0.01$ & $0.05$ & $1$\\
\hline
\end{tabular}
\caption{Simulation parameters}
\label{t:example 3}
\end{table}

\begin{table}[h!]
\begin{center}
\begin{tabular}{c c c c c} 
\toprule
 &  Case A & Case B & Case C & Case D\\ \midrule
 $a_{11}$ & $4$ & $4$& $6$ & $6$\\ 
 $a_{22}$ & $4$ & $4$& $1$ & $1$\\ 
 $a_{12}$ & $4$ & $1$ & $3$ & $1$\\
 $a_{21}$ & $4$ & $1$ & $3$ & $1$\\ 
 $\ell$ & $0.5$ & $0.5$ & $0.5$ & $0.5$\\ 
 $b$ & $0.1$ & $0.1$ & $0.1$ & $0.1$\\
  \bottomrule
\end{tabular}
\caption{Parameters used to generate the trajectories for each case.}\label{table two cell parameters}
\end{center}
\end{table}

\begin{figure}[!h]
    \centering
\begin{subfigure}{0.45\textwidth}
        \centering
        \includegraphics[width=\linewidth]{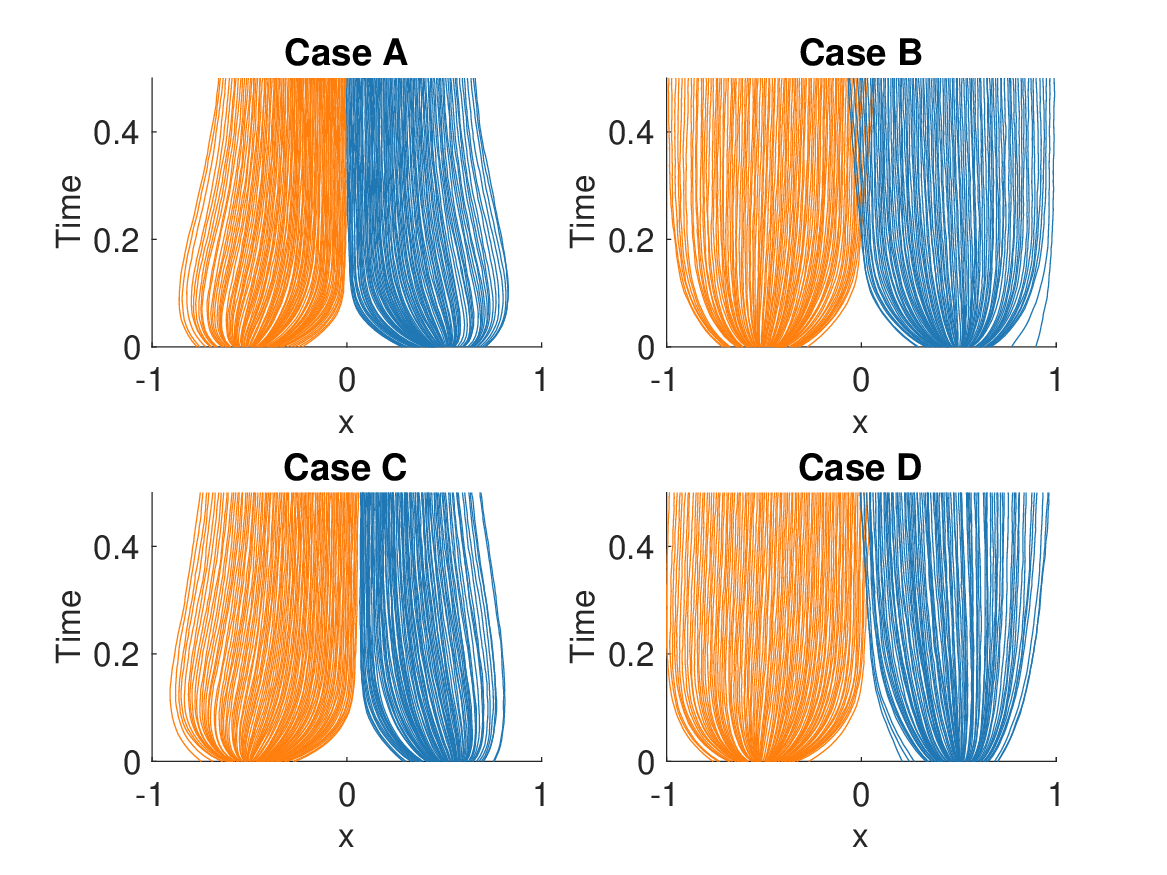}
        \caption{}
        \label{fig:traj_all_a}
    \end{subfigure}
    \hfill
    \hspace{-0.9cm}\begin{subfigure}{0.5\textwidth}
        \centering
        \includegraphics[width=\linewidth]{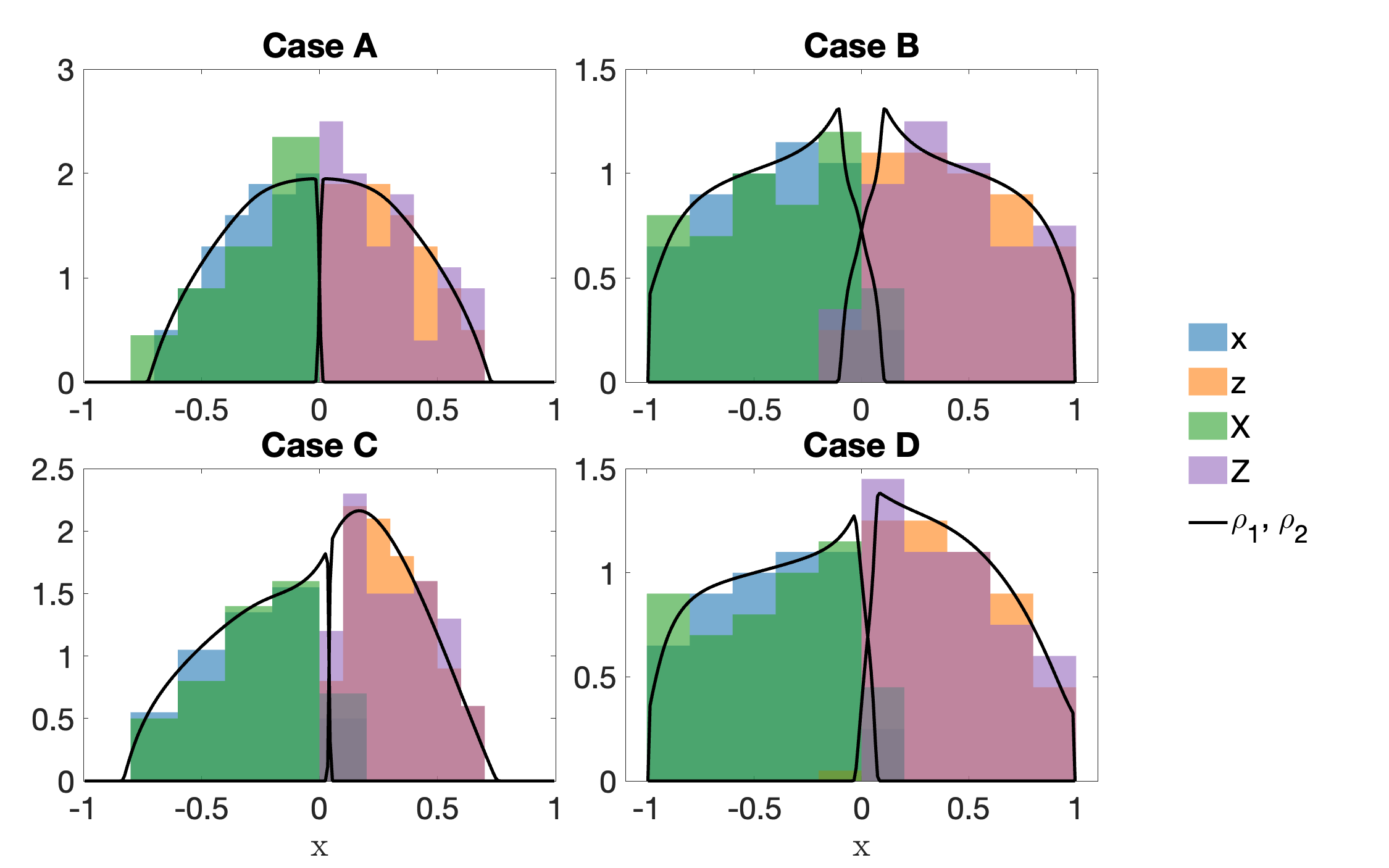}
        \caption{}
        \label{fig:traj_all_b}
    \end{subfigure}

    \caption{Numerical results for the cases described in
    Table~\ref{table two cell parameters}. (a) Generated
    trajectories, $(\mathbf{x}^{N},\mathbf{z}^{N})$, illustrating segregation in Case A, bidirectional invasion
    in Case B, pushing without mixing in Case C, and asymmetric invasion in
    Case D. Panel~(b) Comparison between true trajectories $(\mathbf{x}^{N},\mathbf{z}^{N})$, McKean-Vlasov
    trajectories driven by the PDE solution  $(X_t,Z_t)$,
    and the density solutions of the PDE $(\rho_1^\theta,\rho_2^\theta)$.}
    \label{fig:traj_all}
\end{figure}

In Figure \ref{fig:traj_all_a}, we validate the trajectories for the four cases, where we can clearly see the desired behavior in each example.
We further validate our particle trajectories by comparing the histogram at the last time step with the solution to the corresponding system of PDEs, as well as trajectories of the McKean-Vlasov particles generated using the convolution with the PDE solution, in Figure~\ref{fig:traj_all_b}. Here, each panel corresponds to cases A-D as before, and the plots are similar to Figure~\ref{fig:onepop}: blue and green histograms correspond to histograms generated from particle and McKean-Vlasov particles trajectories, respectively, for population $1$, while orange and purple ones do the same for population $2$. Full lines correspond to the solutions of the PDE. All results are at the final time of the simulations, and for time-dependent simulations see the {Supplementary Material} \cite{Estrada2026data}. These trajectories are now going to be used as synthetic data for the parameter estimation methodology. As we will see below, we chose a set of $J$ trajectories to perform parameter estimation. These trajectories were chosen by sampling integers, uniformly at random, from the full set of trajectories.

In what follows, for each case study we present three types of figures. Trace plots, posterior mean plots, and corner plots. Trace plots show the sampled value of each parameter against the iteration number, together with its true value; they show how quickly the chain moves away from its initial guess and how well it then explores the posterior distribution. Since the first iterations still depend on the initial guess, we discard them as burn-in: for every chain we discard the first $20{,}000$ iterations, chosen by inspecting the trace plots and the negative log-likelihood $\Psi_J$, which reach a stationary regime before this point in almost all experiments (the only exceptions were Case C and Case B with $J=10$); the end of the burn-in is marked by a dotted vertical line in the trace plots. All remaining figures and tables use only the iterations after burn-in. The running posterior mean shows how the parameter estimates settle as samples accumulate. Corner plots show the posterior distribution: diagonal panels contain a smoothed estimate of the marginal posterior density of each parameter, with the true value marked by a dashed line, and off-diagonal panels contain samples from the joint posterior distribution of each pair of parameters, with contours enclosing $50\%$ and $90\%$ of the posterior mass and the true values marked by a black circle. 
In all cases, the axes of the corner plots span the true value $\pm 35\%$, unless the posterior distribution lies outside this range. This only happened once, and will be clearly stated in the relevant caption. For each simulation, we specified the (Gaussian) prior distribution by its mean $m_\theta$ and covariance $C$. The initial guess for the MCMC algorithm was always $m_\theta$.

We first present numerical results for case C. For this case, we only performed one MCMC simulation, as this was by far the most computationally expensive case. We ran the pCN algorithm for $100{,}000$ iterations, with $\beta = 0.1$, using $20$ trajectories as data ($10$ from each population) and the following initial guess / prior mean for the simulation parameters: $a_{11} = 5, \, a_{22} = 3, \, a_{12} = 2, \,  a_{21} = 4, \, b = 0.3, \, \ell = 0.7$, and we used the covariance matrix $C = \operatorname{diag}(0.1, \, 0.1, \, 0.1, \, 0.1, \, 0.01, \, 0.1)$. The choices of $\beta$ and the number of trajectories were based on our extensive numerical simulations, which we discuss in the following subsections.

\begin{figure}[h!]
    \centering
\includegraphics[width=0.475\linewidth]{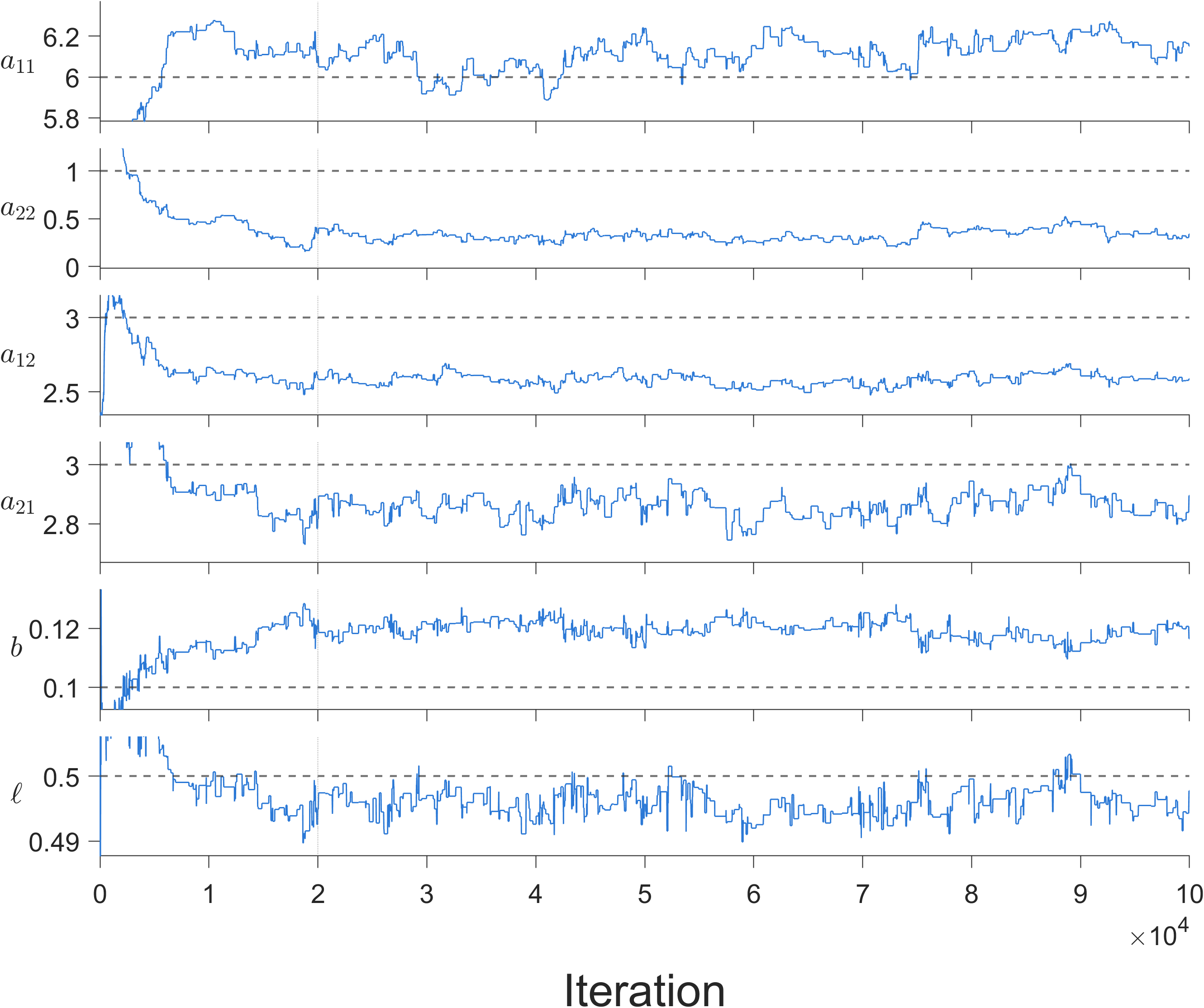}
\includegraphics[width=0.475\linewidth]{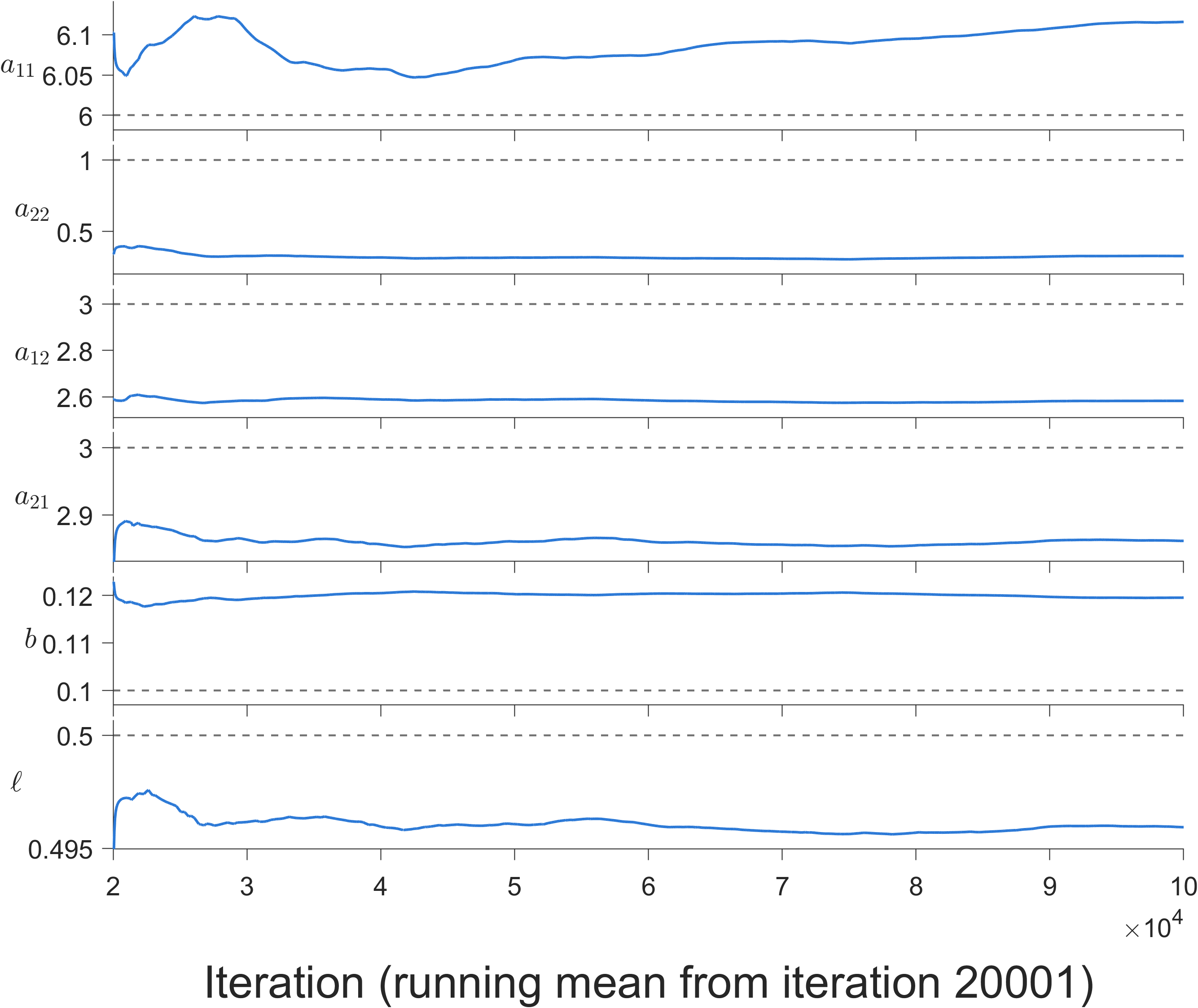}
    \caption{Trace plot (left) and posterior means (right) in solid lines, compared with the true parameter values (dashed lines) for all the parameters as a function of the number of iterations for case C and $\beta = 0.1$, after a burn-in of $20{,}000$ iterations. All other parameters are reported in the text.}
    \label{fig:CaseC_means}
\end{figure}

\begin{figure}[!h]
    \centering
\includegraphics[width=0.9\linewidth]{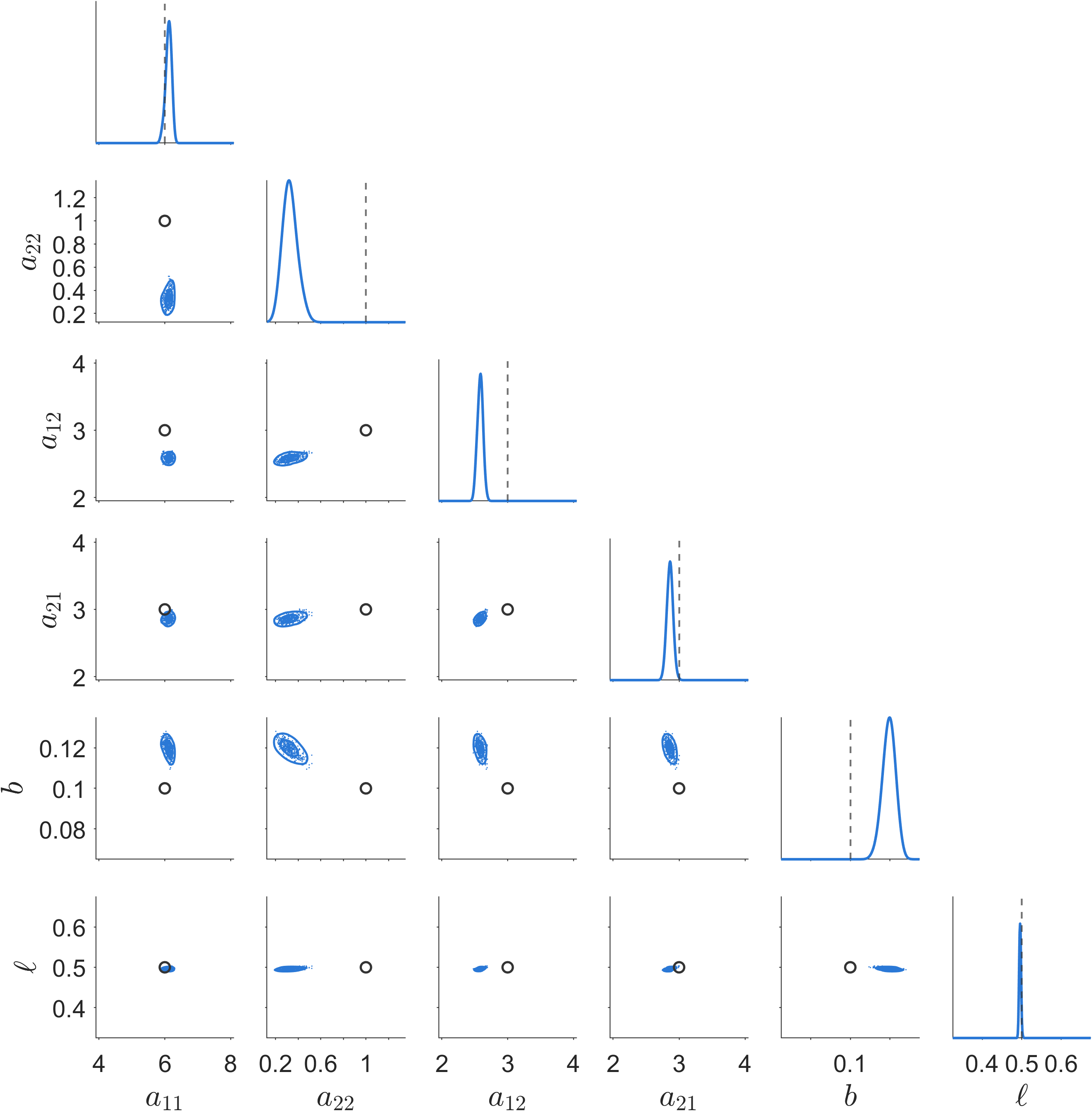}
    \caption{Corner plot for case C with $\beta = 0.1$ and other parameters reported in the text.}   \label{fig:CaseC_posteriors}
\end{figure}

Figure~\ref{fig:CaseC_means} includes the posterior means (full lines) for all parameters for this experiment compared to their true values (dashed lines) as a function of the number of iterations. We see that all parameters (except perhaps $a_{22}$ and $a_{12}$) are reasonably well estimated. 
Furthermore, in Figure~\ref{fig:CaseC_posteriors}, we plot the two-marginal posterior distributions in a $6\times 6$ grid, where entry $(i,j)$ plots parameter $i$ against parameter $j$, with a black circle representing the true values of the pair of parameters; diagonal entries present the smoothed posterior distribution of the corresponding parameter. We can see that most parameters (as described above) converge to accurate estimates, with small variability signaling confidence in the estimates. All the axes range the true value $\pm 35\%$, except for $a_{22}$, whose posterior distribution lies outside this range, showing that this parameter was not well estimated, as discussed earlier.

After presenting our first set of results, we now describe the various numerical simulations we performed to validate our methodology. We focus on three studies: dependence on the MCMC parameter $\beta$, dependence on the number of trajectories, and dependence on the initial guess.

\subsection{Varying the MCMC parameter $\beta$}
For this test, we focused on case A, where there is complete segregation. This choice was motivated by our observations that case A was the ``simplest" in the sense that we obtain consistent results when varying all other parameters/choices. We used $J=20$ trajectories (10 from each population) and tested $3$ values of $\beta$: $0.05, \, 0.1, \, 0.25$.  The prior distribution had mean $m_\theta = [5, \, 3, \, 2, \, 3, \, 0.3, \, 0.7]$ and covariance $C = \operatorname{diag}(0.1, \, 0.1, \, 0.1, \, 0.1, \, 0.01, \, 0.1)$, and we continue to consider the initial guess to be the prior mean. After running the MCMC algorithm for $100{,}000$ iterations, we obtained consistently good results, which we summarize in Table~\ref{tab:caseA} below.
We see that in all cases (except perhaps $a_{22}$) all parameters are estimated very close to the true value of the corresponding parameter. As expected, decreasing $\beta$ results in a higher acceptance rate, with slower convergence. 

\begin{table}[h!]
\centering
\small
\begin{tabular}{ccccc}
\toprule
Parameter & True value & $\beta = 0.05$ & $\beta = 0.1$ & $\beta = 0.25$ \\
\midrule
$a_{11}$ & 4 & 3.937 (0.062) & 3.979 (0.056) & 3.946 (0.076) \\
$a_{22}$ & 4 & 3.091 (0.071) & 3.155 (0.063) & 3.096 (0.115) \\
$a_{12}$ & 4 & 3.625 (0.043) & 3.661 (0.044) & 3.625 (0.054) \\
$a_{21}$ & 4 & 3.944 (0.044) & 3.991 (0.044) & 3.959 (0.075) \\
$b$ & 0.1 & 0.093 (0.003) & 0.089 (0.002) & 0.092 (0.005) \\
$\ell$ & 0.5 & 0.506 (0.002) & 0.507 (0.002) & 0.507 (0.003) \\
\midrule
Accepted & -- & 2527 & 653 & 94 \\
\bottomrule
\end{tabular}
\caption{Posterior means with standard deviations in brackets for Case A for three chains corresponding to different choices of $\beta$.}
\label{tab:caseA}
\end{table}
\begin{figure}[!h]
    \centering
\includegraphics[width=0.475\linewidth]{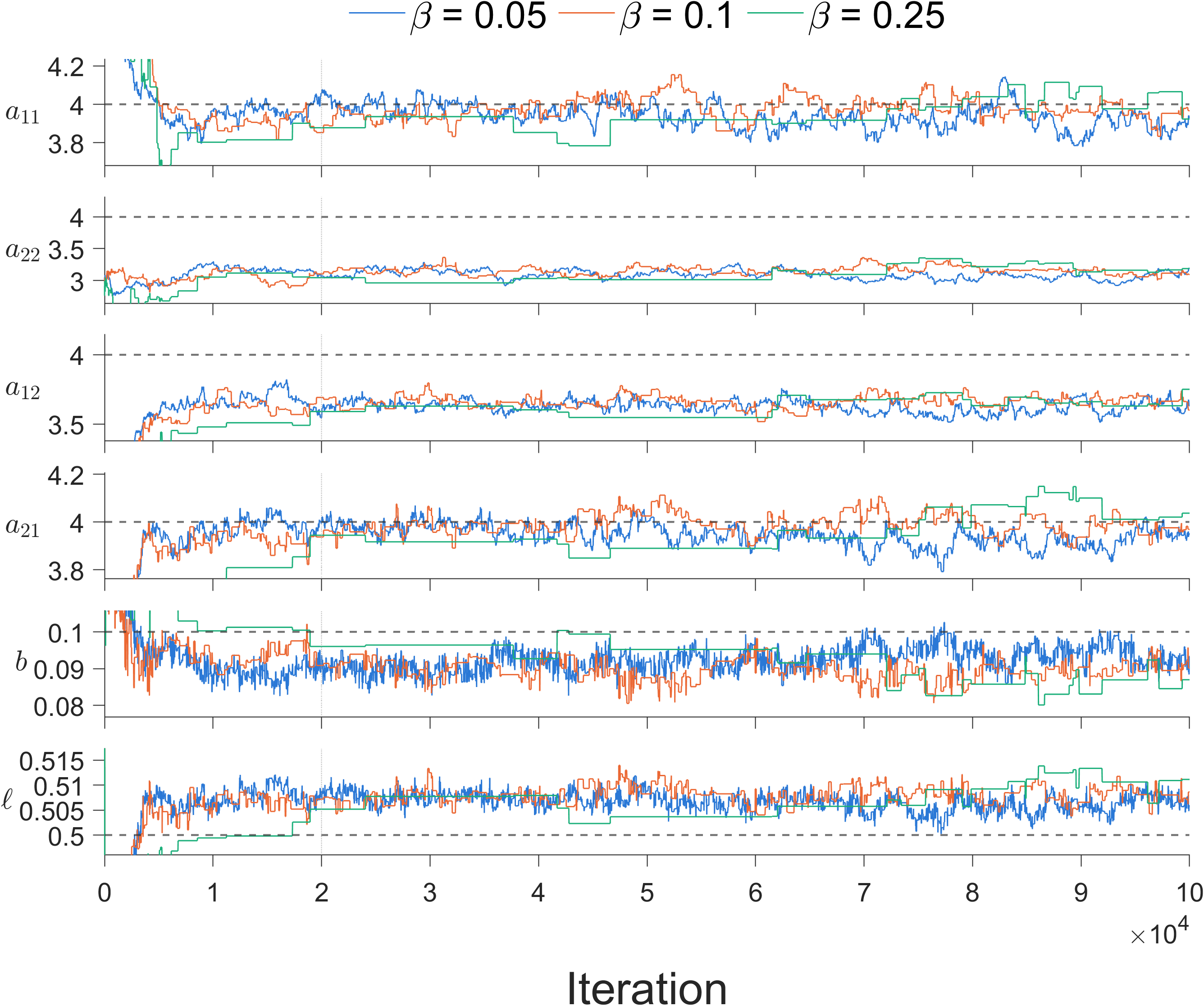}
\includegraphics[width=0.475\linewidth]{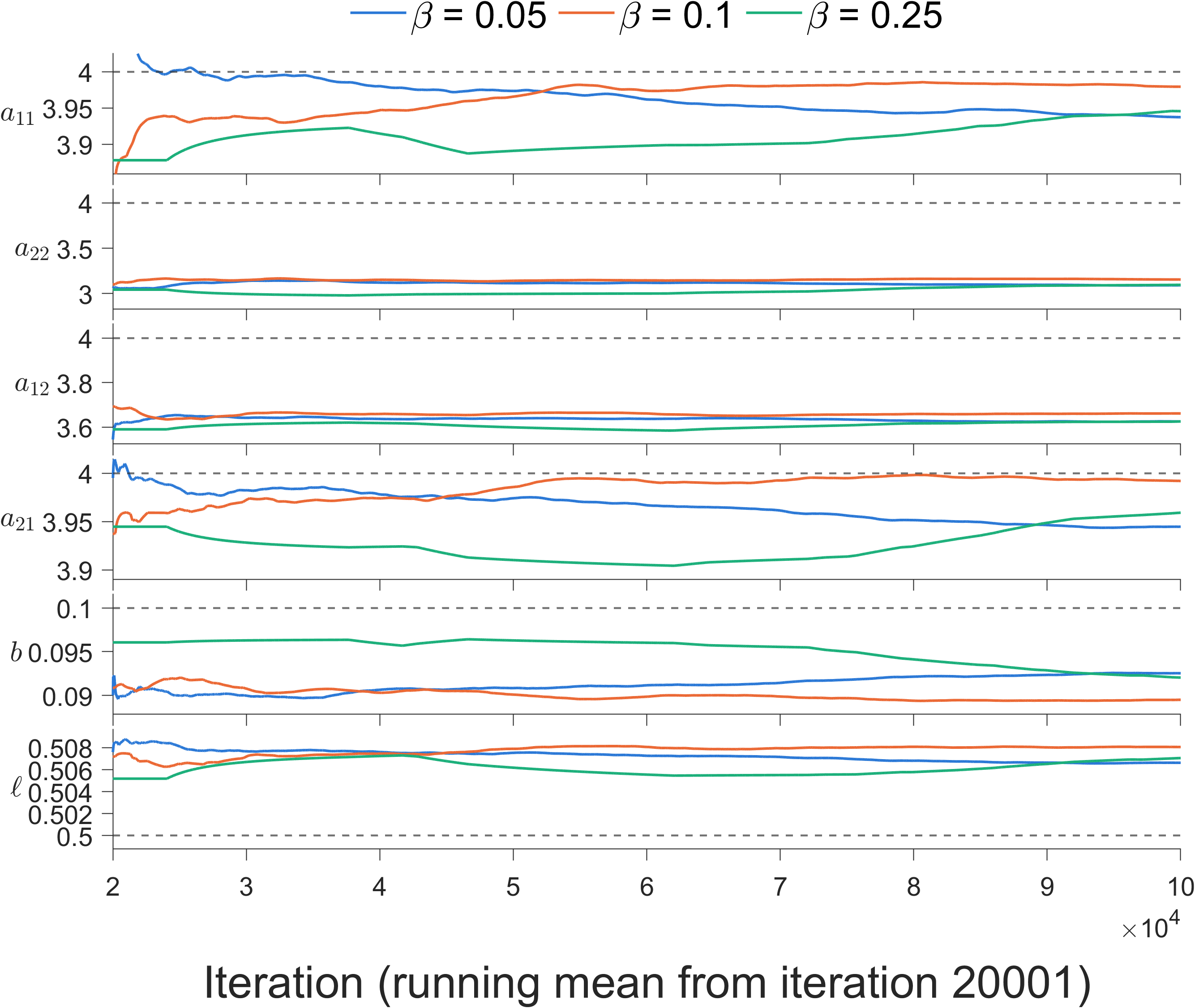}
    \caption{Trace plot (left) and posterior means (right) in solid lines, compared with the true values (dashed lines) for all the parameters as a function of the number of iterations for case A and $\beta = 0.05$ (blue), $\beta = 0.1$ (orange), and $\beta =  0.25$ (green), after a burn-in of $20{,}000$ iterations. All other parameters are reported in the text.} 
    \label{fig:CaseA_means}
\end{figure}

\begin{figure}[!h]
    \centering
 \includegraphics[width=0.8\linewidth]{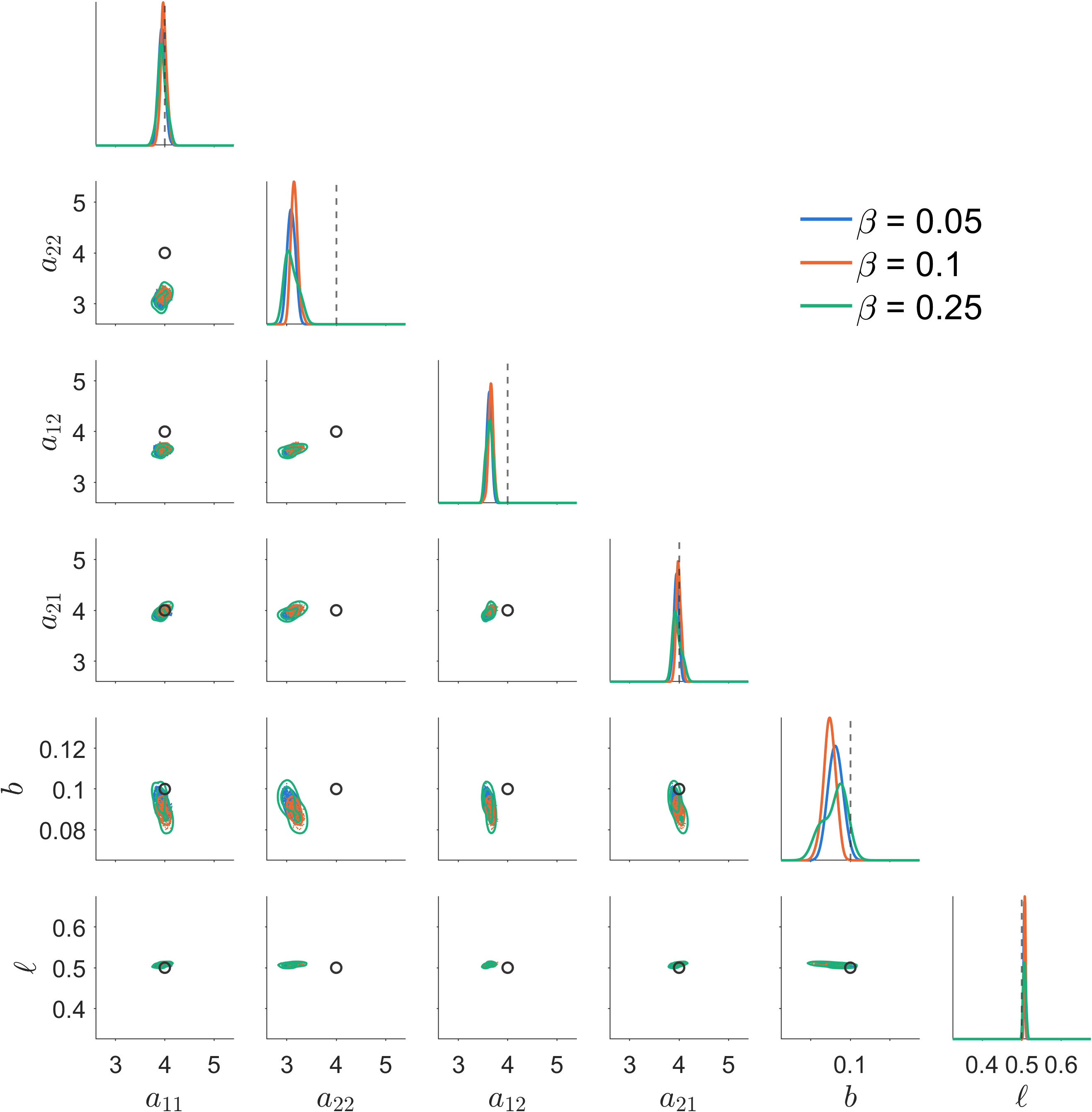}
    \caption{Corner plot for the three chains in case A with $\beta = 0.05, \, 0.1, \, 0.25$ and other parameters and color coding reported in the text. All axes range the true value $\pm 35\%$.}    \label{fig:CaseA_posteriors}
\end{figure}

Figure~\ref{fig:CaseA_means} includes the trace plots and posterior means for all parameters and all chains. Full lines correspond to the MCMC estimate, while dashed lines correspond to the true values, and lines are color-coded by the value of $\beta$. We see that all parameters (except perhaps $a_{22}$) are accurately estimated. To complement this figure, we provide a corner plot in Figure~\ref{fig:CaseA_posteriors}, where diagonal entries present the smoothed posterior distributions for each parameter, and off-diagonal panels include the pairwise marginals for the parameters listed, with a black circle indicating the true value of the parameters. In these figures, we can clearly see that the chains converge to accurate estimates, with small variability signaling confidence in the estimates.
Based on these results, we chose $\beta = 0.1$ for all other simulations, as this value gave us a good balance between acceptance rates and the quality of the results.

\subsection{Varying the number of trajectories}

An important test for our parameter estimation methodology is to quantify how much information we need to obtain reasonable estimates. We tested this for case B: here, we fixed $\beta = 0.1$ and the prior means / initial guesses for $[a_{11}, \, a_{22}, \, a_{12}, \, a_{21}, \, b, \, \ell] = [5, \, 3, \, 2, \, 3, \, 0.3, \, 0.7]$, and used the same covariance matrix $C$ as for the previous cases. We then varied the number of trajectories, with $J=10, \, 20, \, 40$ trajectories ($5,\, 10, \, 20$ from each population). The results are summarized in Table~\ref{tab:caseB} below.

\begin{table}[h!]
\centering
\small
\begin{tabular}{ccccc}
\toprule
Parameter & True value & $J = 10$ & $J = 20$ & $J = 40$ \\
\midrule
$a_{11}$ & 4 & 3.957 (0.178) & 3.999 (0.098) & 3.928 (0.007) \\
$a_{22}$ & 4 & 4.339 (0.192) & 4.598 (0.099) & 4.592 (0.006) \\
$a_{12}$ & 1 & 0.853 (0.042) & 0.846 (0.028) & 0.832 (0.022) \\
$a_{21}$ & 1 & 0.932 (0.035) & 0.804 (0.023) & 0.876 (0.017) \\
$b$      & 0.1 & 0.116 (0.003) & 0.116 (0.003) & 0.111 (0.002) \\
$\ell$   & 0.5 & 0.472 (0.004) & 0.480 (0.003) & 0.486 (0.001) \\
\midrule
Accepted & -- & 2238 & 1299 & 458 \\
\bottomrule
\end{tabular}
\caption{Posterior means with standard deviations in brackets for Case B for three chains corresponding to using a different number of trajectories $J$.}
\label{tab:caseB}
\end{table}

\begin{figure}[!h]
    \centering
\includegraphics[width=0.475\linewidth]{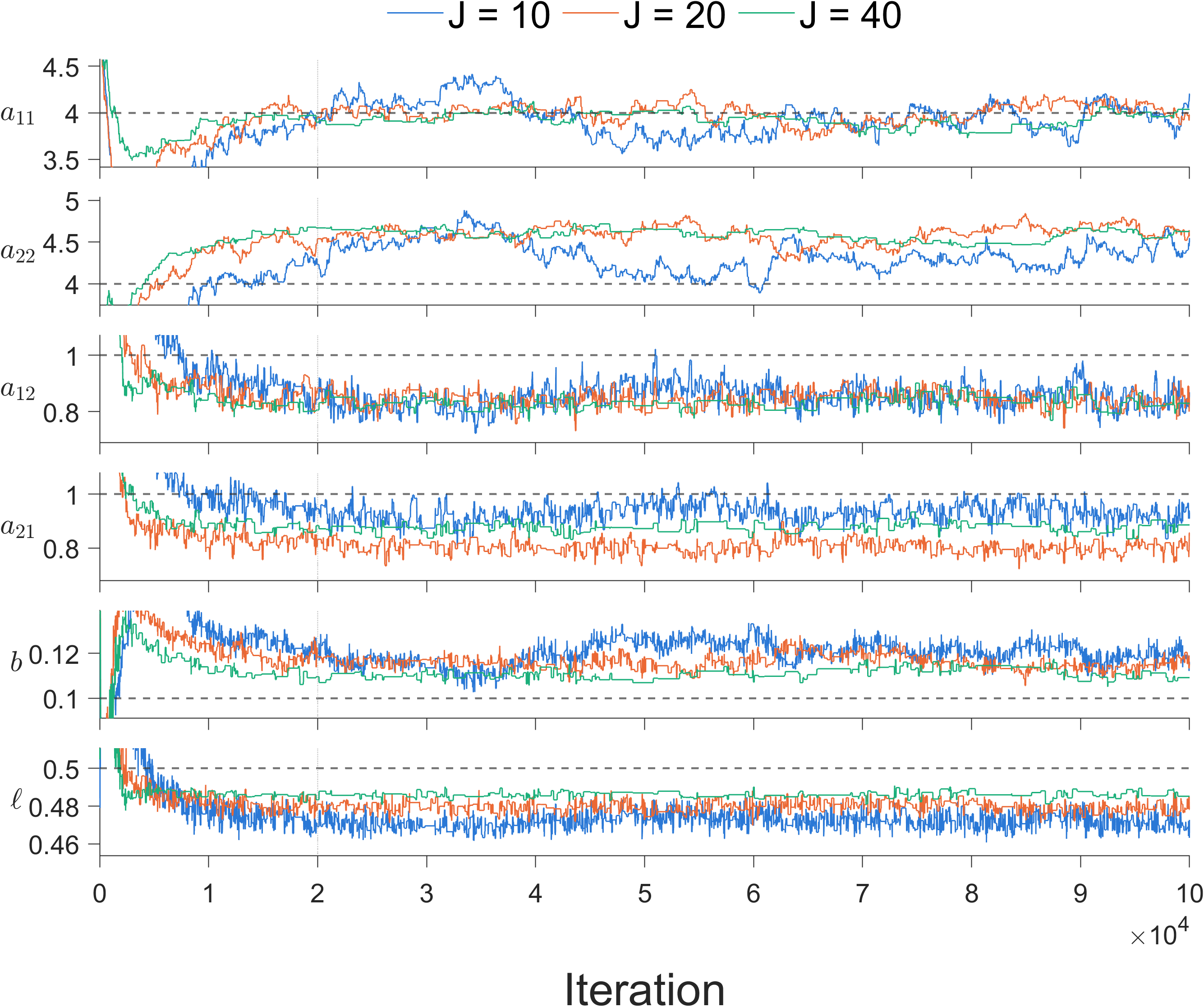}
\includegraphics[width=0.475\linewidth]{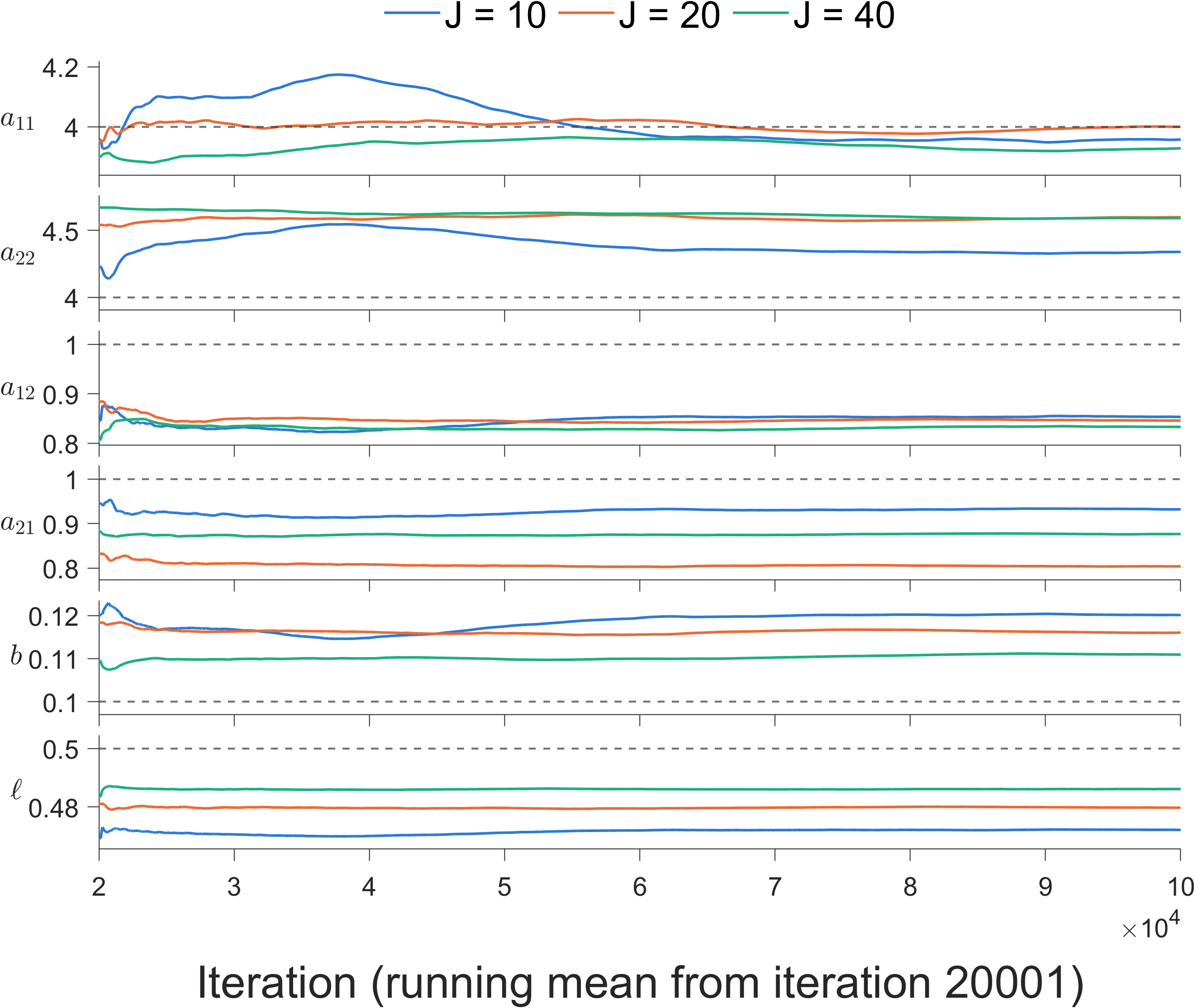}
    \caption{Trace plot (left) and posterior means (right) in solid lines, compared with the true values (dashed lines) for all the parameters as a function of the number of iterations for case B and $J=10$ (blue), $J=20$ (orange), and $J=40$ (green), after a burn-in of $20{,}000$ iterations. All other parameters are reported in the text.}  
    \label{fig:CaseB_means}
\end{figure}

We see that in all cases our estimates are very close to the true value of the parameters. We also see that, surprisingly, increasing the number of trajectories does not necessarily increase the quality of the estimates, but, as expected, it does decrease the standard deviation (and therefore uncertainty in our estimate), as does the number of accepted proposals in the MCMC sampling. We note that when $J=40$ the acceptance rate is very low, which is also responsible for the low standard deviations. We present, in Figure~\ref{fig:CaseB_means}, the posterior means and trace plots for all three cases -- as before, full lines correspond to our estimates in each case, and dashed lines mark the true values of the parameters.  We see that all parameters are accurately estimated. Taking into account the interplay between the accuracy of the estimates and the variance of the corresponding posterior distribution, we will use $J=20$ for the remaining test cases.

\begin{figure}[!h]
    \centering
 \includegraphics[width=0.8\linewidth]{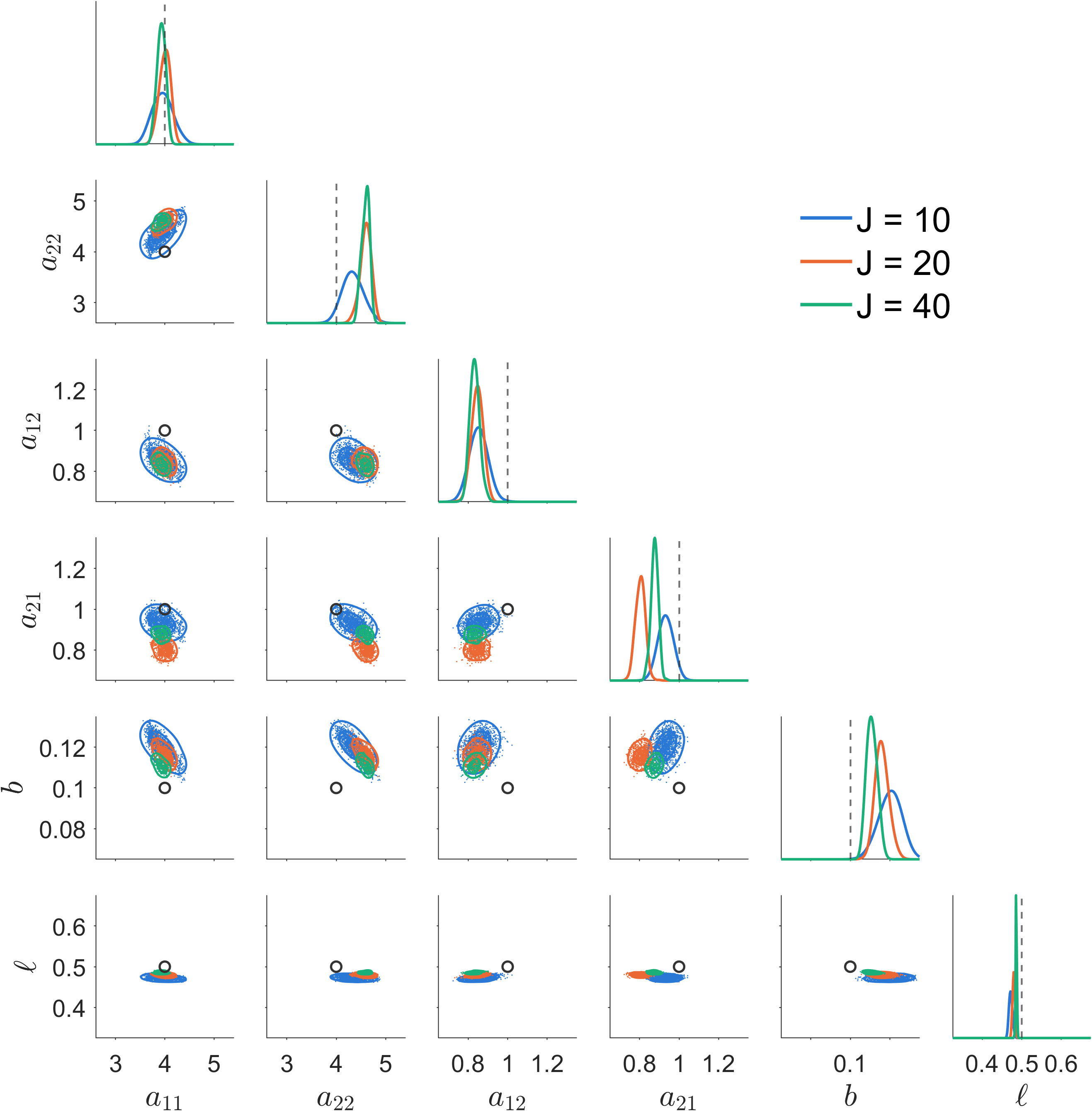}
    \caption{Corner plot for case B with $J = 10, \, J=20, \, J=40$ and other parameters and color coding reported in the text. All axes range the true value $\pm 35\%$.}    \label{fig:CaseB_posteriors}
\end{figure}

To complement our study for case B, we provide a corner plot in Figure~\ref{fig:CaseB_posteriors}, where diagonal entries present the histograms of the posterior distribution for each parameter, and off-diagonal panels include the pairwise marginals for the parameters listed, with a black circle indicating the true value of the parameters, and color coding matching Figure~\ref{fig:CaseB_means}. In these figures, we can clearly see that the chains converge to accurate estimates, with small variability signaling confidence in the estimates.

\subsection{Varying the prior distribution}
In this subsection, we present our numerical experiments for Case D. In this case, we fixed $\beta = 0.1$ and $J=20$ trajectories (10 from each population), and sampled from the posterior distribution for 3 cases with 3 different prior means $m_\theta^i$, $i=1,2,3$ (which were also the corresponding initial guesses) as shown in Table~\ref{case D} below. The covariance matrices were $C^1 = \operatorname{diag}(0.1, \, 0.1, \, 0.1, \, 0.1, \, 0.01, \, 0.1)$, $C^2 = \operatorname{diag}(0.1, \, 0.1, \, 0.1, \, 0.05, \, 0.01, \, 0.1)$, and $C^3 = \operatorname{diag}(0.1, \, 0.1, \, 0.05, \, 0.05, \, 0.01, \, 0.1)$. 

\begin{table}[h!]
\begin{center}
\begin{tabular}{c c c c c} 
\toprule
 &  True value & $m_\theta^1$ & $m_\theta^2$ & $m_\theta^3$\\ 
 \midrule
 $a_{11}$ & $6$ & $5$& $7$ & $7$\\ 
 $a_{22}$ & $1$ & $3$& $2$ & $2$\\ 
 $a_{12}$ & $1$ & $2$ & $4$ & $1$\\
 $a_{21}$ & $1$ & $2$ & $0.5$ & $0.5$\\ 
 $b$ & $0.1$ & $0.3$ & $0.3$ & $0.3$\\ 
  $\ell$ & $0.5$ & $0.7$ & $0.7$ & $0.7$ \\
  \bottomrule
\end{tabular}
\caption{Prior means for the various numerical simulations for case D.}\label{case D}
\end{center}
\end{table}

\begin{figure}[!h]
    \centering
\includegraphics[width=0.475\linewidth]{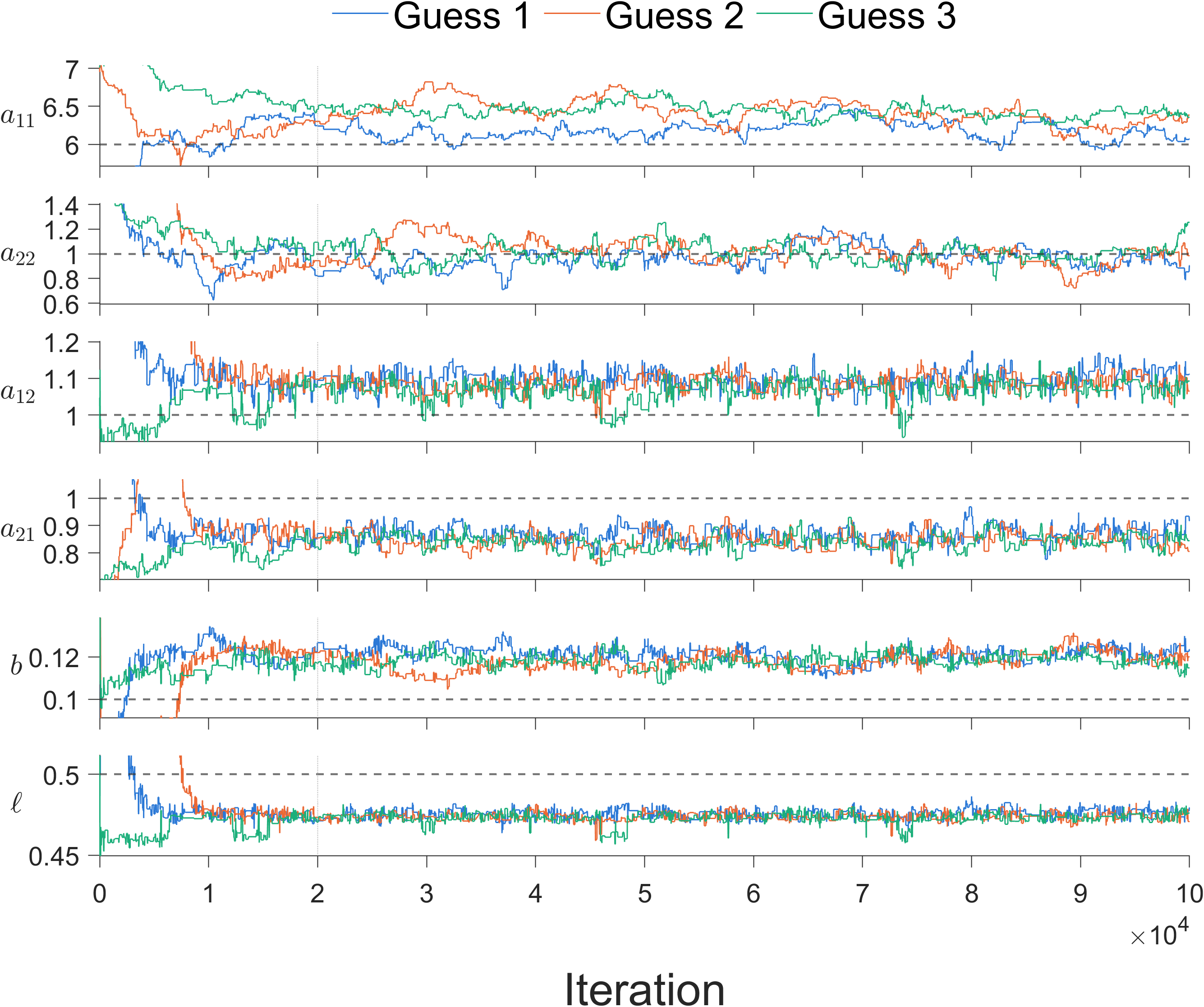}
\includegraphics[width=0.475\linewidth]{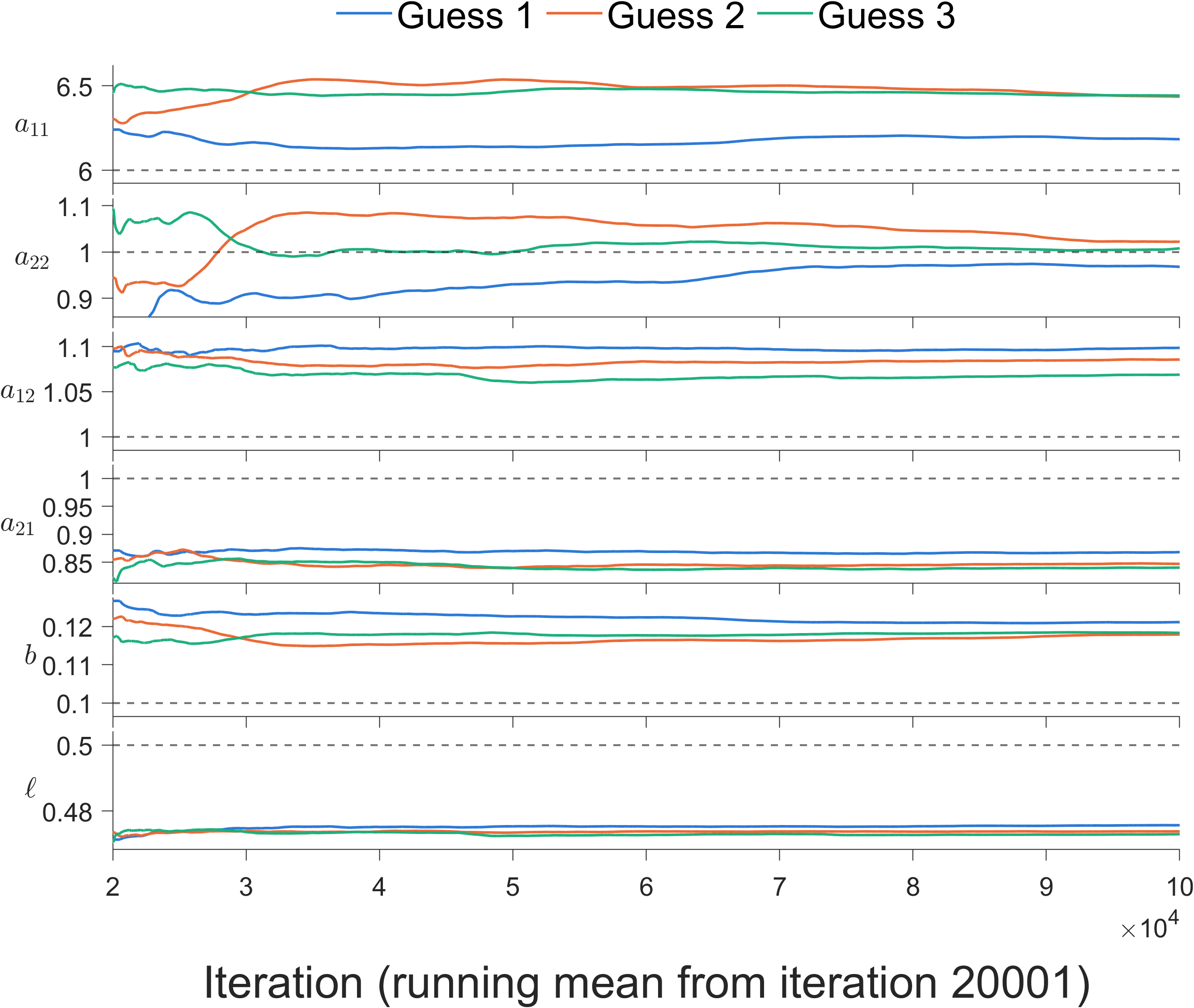}
    \caption{Trace plot (left) and posterior means (right) in solid lines, compared with the true values (dashed lines) for all parameters and chains in case D, after a burn-in of $20{,}000$ iterations. All other parameters are reported in Table~\ref{case D} and the text.} 
    \label{fig:CaseD_means}
\end{figure}

\begin{figure}[!h]
    \centering
 \includegraphics[width=0.9\linewidth]{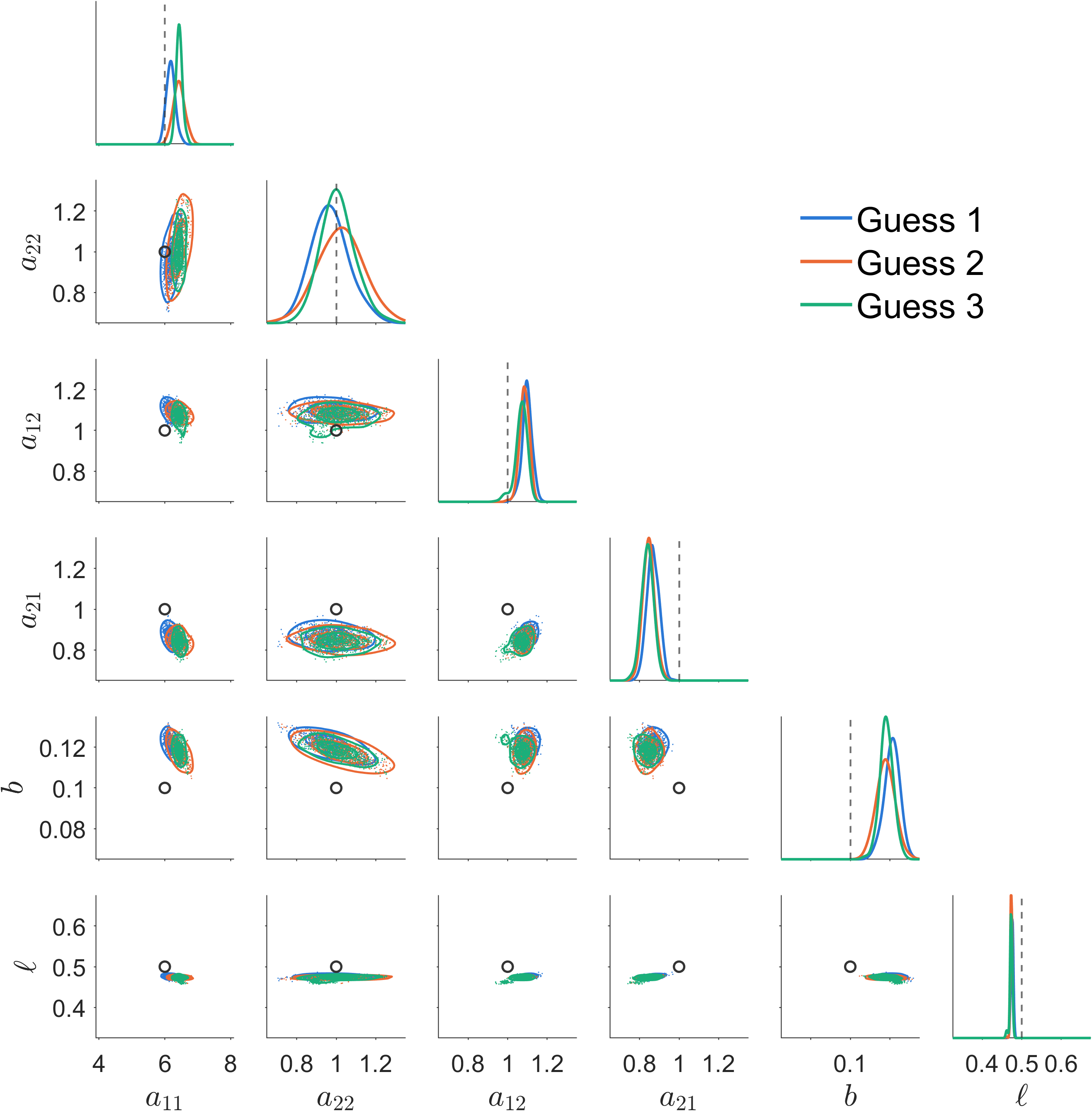}
    \caption{Corner plot for the three chains in case D with all parameters and color coding reported in the text. All axes range the true value $\pm 35\%$.}    \label{fig:CaseD_posteriors}
\end{figure}

The results are presented in Figures~\ref{fig:CaseD_means} and~\ref{fig:CaseD_posteriors}. Diagonal entries show a comparison between the histograms for each parameter, while off-diagonal panels include pairwise posterior marginals. We observe that the posteriors are largely insensitive to the prior: all parameters except $a_{11}$ agree across the three choices to within their posterior standard deviations. 
For $a_{11}$, the posterior means differ by about $0.25$ between the three chains; that is, the posterior is shifted in the direction of its prior mean. This is consistent with the prior variance being only a few times larger than the posterior variance, so that the prior still carries some weight for this parameter. For clarity, we also compare and summarize the results in Table~\ref{tab:caseD} below.
 
\begin{table}[h!]
\centering
\begin{tabular}{ccccc}
\toprule
Parameter & True value & Guess 1 & Guess 2 & Guess 3 \\
\midrule
$a_{11}$ & 6 & 6.183 (0.119) & 6.435 (0.156) & 6.441 (0.086)\\
$a_{22}$ & 1&  0.968 (0.084) & 1.022 (0.102) & 1.008 (0.079) \\
$a_{12}$ & 1 & 1.099 (0.024) & 1.085 (0.022) & 1.068 (0.029) \\
$a_{21}$ & 1 & 0.868 (0.029) & 0.847 (0.028) & 0.840 (0.029) \\
$b$     & 0.1 & 0.121 (0.003) & 0.127 (0.004) & 0.118 (0.003) \\
$\ell$  & 0.5 & 0.476 (0.002) & 0.473 (0.002) & 0.473 (0.003) \\
\midrule
Accepted &  & 1094 & 927 & 1018 \\
\bottomrule
\end{tabular}
\caption{Posterior means with standard deviations in brackets for Case D for three chains corresponding to different prior means.}
\label{tab:caseD}
\end{table}

\begin{figure}[!h]
    \centering
\includegraphics[width=0.95\linewidth]{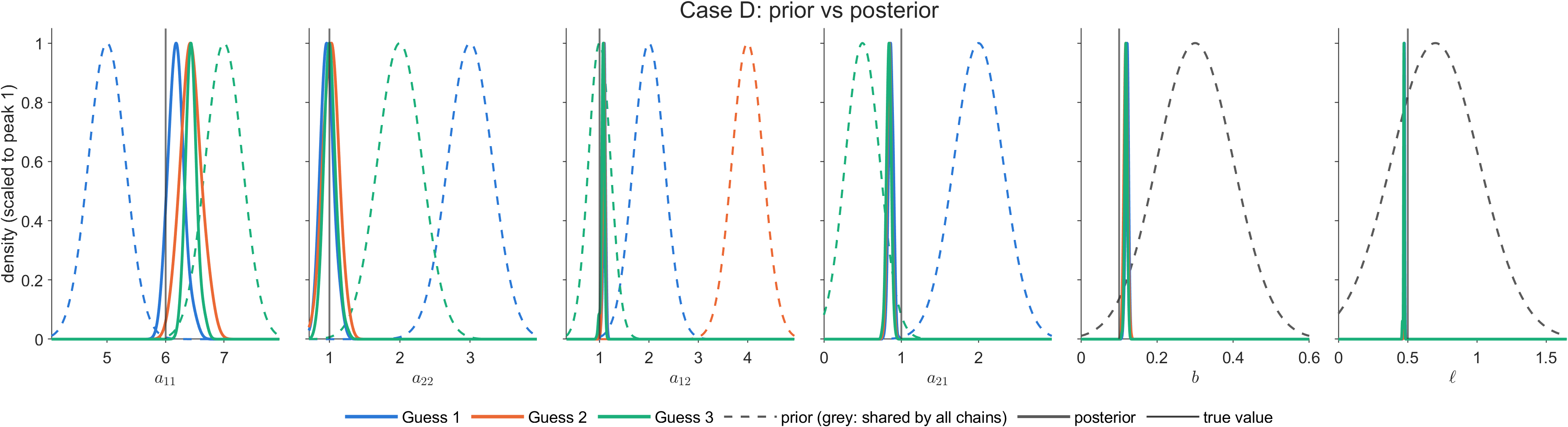}
    \caption{Prior distributions and corresponding posterior distributions for each parameter in the three chains from case D. All color coding matches the earlier figures.} 
    \label{fig:CaseD_priors}
\end{figure}

We finally include, in Figure~\ref{fig:CaseD_priors}, a further comparison where we can see the prior and posterior distributions for all parameters and all three cases, clearly showing the results outlined above.

\subsection{Summary}
We performed extensive numerical simulations to test our parameter estimation methodology for all 4 cases of interest in our two-population model. In all 4 cases, we sampled from the posterior distribution described in Section~\ref{sec: parameter estimation}, testing how robust the methodology is to all model-independent parameters (the parameter $\beta$ in the MCMC methodology, initial guess, number of trajectories), and obtained accurate estimates in all cases. We observed that $\ell$ and $b$ were always accurately estimated, which can be seen in the precision of the estimates, as well as the small variance of the corresponding marginal distributions. These small variances indicate strong identifiability of these parameters (or, conversely, small flexibility in the model when it comes to these parameters). There was higher uncertainty when estimating the relative strength parameters $a_{pq}$. This is to be expected, as it is known that there are boundaries in parameter space which determine the type of behavior observed (between cases A-D), and therefore, from a finite number of trajectories, it might not be possible to know these parameters exactly, a common difficulty in models of cell populations, see e.g. \cite{simpson2020practical}, as varying one of them might lead to similar macroscopic behavior. 

\section{Conclusions} \label{sec: conclusion}

We developed a Bayesian parameter-estimation framework for biologically motivated models of cell--cell adhesion using partial trajectory data based on the strategy proposed in \cite{gomes2019parameter} for crowd modeling. The approach combines a microscopic description of cell motion through interacting sto\-chas\-tic particle systems with a macroscopic description in terms of nonlinear, nonlocal PDEs. This trajectory-density formulation makes it possible to construct a likelihood from individual trajectories while carrying out the inference through the corresponding population densities, thereby avoiding the need to resolve the full particle system at every step of the estimation procedure.

We first considered a one-population model with nonlocal attraction and short-range repulsion, simultaneously estimating the interaction strength, repulsion radius, and nonlinear diffusion coefficient from synthetic data. The method recovered these parameters accurately and provided posterior distributions to quantify uncertainty.
We then applied the framework to two interacting populations, estimating six parameters across four distinct regimes: segregation, bidirectional invasion, pushing without mixing, and asymmetric invasion. The results show that the method can distinguish different interaction mechanisms, with estimation accuracy remaining relatively robust to the number of trajectories, the MCMC parameter $\beta$, and the initialization.

The present study is based on synthetic trajectories, which provides a controlled setting in which the true parameters are known, and the performance of the inference framework can be assessed systematically. A natural next step is to apply the methodology to experimentally observed cell trajectories. This will require accounting for features that are absent from the current synthetic setting, including measurement error, incomplete or irregularly sampled trajectories, observation intervals much coarser than the time step used here, uncertainty in the initial density, and possible mismatch between the assumed interaction law and the true biological dynamics. It will also be important to examine whether all model parameters remain identifiable from realistic amounts of experimental data, and to determine how prior information or complementary measurements can be incorporated when the trajectory data alone are insufficient.

More broadly, the framework developed here provides a route from single-cell observations to quantitative interaction laws at the population scale. By turning partial trajectory data into interpretable estimates of adhesion and repulsion mechanisms, it opens the possibility of using mathematical models not only to reproduce observed collective behavior, but to infer the biophysical rules that generate them.

\section*{Acknowledgements}

JAC and GER were supported by the Advanced Grant Nonlocal-CPD (Nonlocal PDEs for Complex Particle Dynamics: Phase Transitions, Patterns and Synchronization) of the European Research Council (ERC) under the European Union Horizon 2020 research and innovation programme (grant 883363). JAC was partially supported by the ``Maria de Maeztu'' Excellence Unit IMAG, reference CEX2020-001105-M, funded by MCIN/AEI/10.13039/501100011033/ and by the EPSRC EP/V051121/1. GER would like to acknowledge the support from the Spanish grant PID2022-143012NA-100. We would like to thank Hideki Murakawa for helpful discussions. 

\bibliographystyle{abbrv}
{ \bibliography{sample}}

\end{document}